\documentclass[aps,prx,twocolumn,superscriptaddress,10pt]{revtex4-2}
\usepackage{amsmath}
\usepackage{amsfonts}
\usepackage{amssymb}
\usepackage{array}
\usepackage{bm}
\usepackage{booktabs}
\usepackage{braket}
\usepackage{cancel}
\usepackage{dcolumn}
\usepackage{graphicx}
\usepackage{hyperref}
\usepackage{mathtools}
\usepackage{multirow}
\usepackage{siunitx}
\usepackage{spreadtab}
\usepackage[caption=false]{subfig}
\usepackage{xcolor}
\usepackage{upgreek} 
\usepackage{tabularx} 
\usepackage[noabbrev]{cleveref}
\usepackage{threeparttablex}
\usepackage{eucal}
\usepackage{float}

\usepackage{pax} 
\hypersetup{
breaklinks=true,   
colorlinks=true,    
linkcolor=blue,
citecolor=blue,
urlcolor=blue,
}
\graphicspath{{./figures/}}		

\newcommand{\drift}{$\theta^{k^i}_s$}

\begin{document}

\title{First-principles theory of hydrodynamic and tomographic electron transport}

\author{Changpeng Lin}
\email{cl834@cam.ac.uk}
\affiliation{Theory and Simulation of Materials (THEOS), and National Centre for Computational Design and Discovery of Novel Materials (MARVEL), \'Ecole Polytechnique F\'ed\'erale de Lausanne, 1015 Lausanne, Switzerland}%
\affiliation{Department of Materials Science and Metallurgy, University of Cambridge, 27 Charles Babbage Road, Cambridge CB3 0FS, United Kingdom}
\author{Nicola Marzari}
\affiliation{Theory of Condensed Matter, Cavendish Laboratory, University of Cambridge, Cambridge CB3 0US, United Kingdom}%
\author{Andrea Cepellotti}
\affiliation{John A. Paulson School of Engineering and Applied Sciences, Harvard University, Cambridge, Massachusetts 02138, United States}
\author{Boris Kozinsky}
\affiliation{John A. Paulson School of Engineering and Applied Sciences, Harvard University, Cambridge, Massachusetts 02138, United States}
\affiliation{Robert Bosch LLC Research and Technology Center, Watertown, Massachusetts 02472, United States}
\author{Jennifer Coulter}
\email{jcoulter@flatironinstitute.org}
\affiliation{Center for Computational Quantum Physics,
             Flatiron Institute,
             162 5th Avenue, New York, New York 10010, United States}
\affiliation{John A. Paulson School of Engineering and Applied Sciences, Harvard University, Cambridge, Massachusetts 02138, United States}

\date{\today}

\begin{abstract}
Electron-electron (el-el) scattering plays a definitive role in a wide range of material properties, including charge transport from standard diffusive to hydrodynamic regimes. 
The tomographic regime, predicted to appear between the ballistic and conventional hydrodynamic regimes, can cause unconventional electrical conduction and viscous behavior in two-dimensional systems. To directly predict these effects in realistic material conditions, we develop a first-principles strategy to compute el-el scattering via Wannier interpolation of the screened Coulomb interaction matrix elements from many-body perturbation theory. We combine this with the direct diagonalization (relaxons) solution to the linearized Boltzmann transport equation to study hydrodynamic transport in doped graphene. Through a spectral analysis of the scattering matrix, we observe a separation of the decay times of odd and even eigenmodes of the matrix, providing evidence for a tomographic regime at low temperatures. From these modes we predict the temperature-dependent electron viscosity and show it scales as $T^{-2}$ below 50 K, consistent with Fermi liquid theory, evolving to a approximate $T^{-1}$ behavior with increasing temperature due to changes in scattering phase space. 
\end{abstract}

\maketitle

\renewcommand{\figurename}{Fig.}

\section{Introduction}

Though the study of electron hydrodynamics extends back to the 1960s~\cite{Gurzhi1963,Gurzhi1968, hui2025hydrodynamics,lucas2018hydrodynamics}, ongoing advances in experimental measurements of electron viscosity~\cite{Sarypov2025,Bandurin2016,Kumar2017,Berdyugin2019,Zeng2024}, hydrodynamic flow profiles~\cite{Sulpizio2019,Kumar2022,ku2020imaging,geurs2025supersonic}, current vortices and whirlpools~\cite{Palm2024,AharonSteinberg2022}, and hydrodynamic behavior in an increasing number of materials~\cite{deJong1995,Keser2021,Sarypov2025,Moll2016,Gooth2018,AharonSteinberg2022,Vool2021} continue to reveal new physics. 

In graphene, the best established electron hydrodynamic material~\cite{crossno2016observation,Bandurin2016,Bandurin2018,Berdyugin2019,Kumar2017,Zeng2024,Kim2020,Sulpizio2019,Kumar2022,Huang2023,Palm2024,ku2020imaging}, improved measurements of electron viscosity~\cite{Keser2021,Sarypov2025,Kumar2017,Zeng2024, Madhogaria2026} have challenged the standard Fermi liquid description of electron-electron (el-el) interactions.
Specifically, recent experiments suggest the the temperature ($T$)-dependent electron viscosity of monolayer and bilayer graphene above 50 K scales as $T^{-1}$~\cite{Zeng2024}, rather than the close to $T^{-2}$ scaling expected from Fermi liquid theory at low temperatures, which was observed in earlier experiments~\cite{Kumar2017}.
This anomalous $T^{-1}$ scaling of viscosity was also demonstrated for intermediate to high temperatures in the two-dimensional (2D) electron gas of superballistic GaAs point contacts~\cite{Sarypov2025}, with conventional $T^{-2}$ behavior recovered at low-temperatures. 

A number of studies~\cite{Ledwith2019a,Ledwith2019b,Hofmann2022,Hofmann2023,Kryhin2023,Zeng2024,Nilsson2025,Kryhin2025} have recently discussed the ``tomographic'' transport regime as a possible origin of such anomalous $T$-scaling of the viscosity.
First predicted by Gurzhi~\cite{Gurzhi1995}, this novel transport regime can emerge in 2D electron systems between the typical Knudsen and Poiseuille regimes due to a separation of the relaxation times of even and odd modes of charge transport.
While some works suggest such tomographic transport leads to unusual $T$-scaling behavior~\cite{Kryhin2025,Zeng2024,Madhogaria2026,Kryhin2023}, others propose that challenges in extracting viscosities from experiments may introduce this scaling, which is done via hydrodynamic models~\cite{Starkov2026,Ben2026}.

First-principles transport calculations could capture these effects and help to clarify open questions regarding the temperature scaling of viscosity and the odd-even angular relaxation of the Fermi surface.
However, a lack of a first-principles theory for computing el-el scattering and resulting transport coefficients prevents such analysis.
Existing \emph{ab initio} studies on el-el interactions are based on first-principles many-body Green's function approaches~\cite{Hybertsen1986,Onida2002}, which have been performed to investigate hot-electron lifetimes in metals~\cite{Campillo1999,Echenique2000,Ladstdter2004} and carrier dynamics in semiconductors such as impact ionization~\cite{Kotani2010} and Auger recombination~\cite{Govoni2011,Kioupakis2015,Bushick2023}.
These electron lifetimes are typically calculated within the $GW$ approximation~\cite{Campillo1999,Echenique2000,Ladstdter2004}, which is a zero-temperature formalism and neglects an explicit $T$-dependence.
Specifically, the quasiparticle scattering rates from the imaginary part of $GW$ self-energy can only account for impact-ionization processes~\cite{Kotani2010}, where a high-energy quasiparticle decays into a lower state by creating an electron-hole pair. 
Another possibility is to apply Fermi's golden rule to directly evaluate four-particle scattering rates~\cite{Govoni2011,Kioupakis2015,Bushick2023}. This requires prohibitively expensive calculations of the screened Coulomb matrix elements, a rank seven tensor in bands and wave vectors, for a dense sampling of the Brillouin zone.
Current state-of-the-art studies~\cite{Govoni2011,Kioupakis2015,Bushick2023} avoid this challenge using model dielectric functions~\cite{Cappellini1993}.
In another important recent work computing hydrodynamic transport from el-el interactions in graphene~\cite{Paul2026}, a model representation of the Coulomb interaction was used to reduce computational cost.

Compounding the problem, hydrodynamic effects cannot be described by the simplified relaxation time approximation (RTA), which treats carrier dynamics as single-particle excitations with a well-defined decay time or mean free path.
Instead, collective excitations in the hydrodynamic regime must be captured using an exact solution to the Boltzmann transport equation (BTE), which requires the entire collision matrix evaluated on a dense wave vector grid.

Here, we overcome these challenges to perform \emph{ab initio} calculations of hydrodynamic transport dominated by el-el scattering to directly compute the temperature scaling of viscosity in the tomographic regime of doped graphene.
We begin with a new method to efficiently interpolate the screened Coulomb interaction matrix elements to predict el-el scattering. 
We then construct the full scattering matrix of four-particle collisions, solve the linearized BTE by diagonalization to compute electrical resistivity and viscosity, and obtain the collective modes defining transport.
Applying these techniques to doped monolayer graphene, we establish evidence for the existence of a tomographic regime. 
We find the shear viscosity exhibits a clear $T^{-2}$ scaling at low temperatures, with intermediate temperatures showing a smaller exponent due to changes in the phase space for scattering. 
%
\section{Methods}

\subsection{Linearized Boltzmann transport formalism}

The linearized Boltzmann transport equation has successfully been used to describe the transport properties of many materials~\cite{Ponce2021,Claes2025}. It is well established that the conventional RTA solution to the BTE, which considers only the diagonal components of the scattering matrix as single-particle excitations, fails to describe hydrodynamic transport~\cite{Fugallo2014,Cepellotti2015,Cepellotti2016}.
Specifically, the particle number, energy, and crystal momentum are not conserved when the off-diagonal elements are neglected.
We therefore exactly solve the linearized Boltzmann transport equation by constructing the full scattering matrix and diagonalizing it to predict the electrical conductivity and viscosity, with the relevant background and theory laid out below. 

We consider the quasiparticle picture within the $GW$ approximation to improve the electronic structure by incorporating correlation effects and screened Coulomb interactions, with additional details in Appendix~\ref{app:calculations}.
When a system of quasiparticles is driven out of equilibrium by an external field, the evolution of their distribution function $f_s$ can be described by the semi-classical BTE, with $s = (\mathbf{k}, n, \upsilon)$ as a combined index describing a wave vector $\mathbf{k}$, band $n$, and spin $\upsilon$ state. 
For steady-state (no explicit time dependence) transport, the linearized quasiparticle BTE under the gradients of $\bar{\mu}$ and $\mathbf{u}$ reads,
\begin{equation}\label{eq:quasiparticle_BTE}
\mathbf{v}_s\cdot\left[\dfrac{\partial \bar{f}_s}{\partial \varepsilon_s}e\mathbf{E}+\left(\left.\frac{\partial f^\mathrm{d}_s}{\partial \mathbf{u}}\right|_{\mathbf{u=0}}\cdot\nabla\mathbf{u}\right)\right]=-\sum_{s'}A_{s,s'}\phi_{s'},
\end{equation}
where $\mathbf{v}_s$ and $\bar{f}_s$ are the group velocity and Fermi--Dirac (equilibrium) distribution of a quasiparticle $s$, respectively, $\mathbf{E}=-\nabla\bar{\mu}=-\nabla(\varphi+\mu/e)$ is an electric field arising from the gradients of both the electrostatic potential $\varphi$ and the chemical potential $\mu$, $e$ is the elementary charge unit, and $A_{s,s'}$ is the quasiparticle scattering operator with the corresponding eigenvector $\phi_s$ as the first-order perturbations to equilibrium populations.
The quasiparticle scattering operator $\mathbf{A}$ is constructed by considering the typical el-el collisions ($s_1,s_2\to s_3,s_4$), whose transition probability can be computed via Fermi’s golden rule.
Furthermore, the Hermitian character of electronic interactions and their microscopic reversibility means that $\mathbf{A}$ is symmetric and positive semi-definite, proven in more detail in the supplemental material.

\subsection{Relaxon solution to the linearized BTE}

The electrical conductivity and viscosity are related to the out-of-equilibrium electron population in response to gradients in electrochemical potential $\bar{\mu}$ and drift velocity $\mathbf{u}$ fields, $\delta \tilde{f}_s$.
We calculate this response using an exact solution obtained via diagonalization
~\cite{Hardy1970,Cepellotti2016,Simoncelli2020},
\begin{equation}\label{eq:relaxons}
\sum_{s'} \tilde{\Omega}_{s,s'} \theta^{\alpha}_{s'} = \frac{1}{\tau_{\alpha}} \theta^{\alpha}_s,
\end{equation}
where $\tilde{\Omega}_{s,s'}$ is the symmetrized scattering matrix constructed from el-el scattering rates, and $1/\tau_\alpha$ and $\theta^{\alpha}_{s}$ are its eigenvalues and eigenvectors with mode index $\alpha$. $\theta^{\alpha}_{s}$ denotes the amplitude of each electron state's contribution to a collective deformation of the electron populations near the Fermi surface. These collective modes are denoted in the literature as ``relaxons"~\cite{Cepellotti2016}, as they are associated with a well-defined relaxation time, $\tau_\alpha$. 

This symmetrized form of the scattering matrix $\tilde{\boldsymbol{\Omega}}$ is obtained via the transformation of the standard scattering matrix $A_{s,s'}$, by $\tilde{\Omega}_{s,s'}=A_{s,s'}/\sqrt{\bar{f}_s(1-\bar{f}_s)\bar{f}_{s'}(1-\bar{f}_{s'})}$, so that the matrix acts on a symmetrized out-of-equilibrium population, $\delta\tilde{f}_{s'}=\sqrt{\bar{f}_{s'}(1-\bar{f}_{s'})}\phi_{s'}$ (additional details in the supplemental material). 
Its matrix elements are calculated as,
\begin{align}\label{eq:scatt_mat_Omega_elements}
\tilde{\Omega}_{s_1,s_2}=&\sum_{s_3,s_4,s_5}\EuScript{L}_{s_1,s_3}^{s_4,s_5}\delta_{s_1,s_2}\left[\bar{f}_{s_3}(1-\bar{f}_{s_4}-\bar{f}_{s_5})+\bar{f}_{s_4}\bar{f}_{s_5}\right] \nonumber \\
&+\frac{1}{4}\sum_{s_3,s_4}\left[\EuScript{L}_{s_1,s_2}^{s_3,s_4}-\EuScript{L}_{s_1,s_3}^{s_2,s_4}-\EuScript{L}_{s_3,s_2}^{s_1,s_4}\right] \nonumber \\
&\times\mathrm{sech}\left(\frac{\beta\varepsilon_{s_3}}{2}\right)\mathrm{sech}\left(\frac{\beta\varepsilon_{s_4}}{2}\right),
\end{align}
where $N_\mathbf{k}$ is the number of $\mathbf{k}$-points used to integrate the Brillouin zone and the Dirac delta function $\delta(\varepsilon)$ imposes the energy conservation during particle collisions. 

In Eq.~\ref{eq:scatt_mat_Omega_elements}, we have introduced the notation $\EuScript{L}_{s_1,s_2}^{s_3,s_4}=\frac{2\pi}{N_\mathbf{k}^2\hbar}\left|\Gamma_{s_1,s_2}^{s_3,s_4}\right|^2\delta(\varepsilon_{s_1}+\varepsilon_{s_2}-\varepsilon_{s_3}-\varepsilon_{s_4})$, where $\Gamma_{s_1,s_2}^{s_3,s_4}$ are the four-particle coupling matrix elements computed using the random phase approximation as described in Appendix~\ref{app:ee_interaction_mat_els}. We interpolate these coupling matrix elements to the very fine $\mathbf{k}$-grids used to converge calculations in this work via the new Wannier interpolation method detailed in Appendix~\ref{app:wannier_interp}.

The orthonormalization condition for the eigenvectors of the symmetrized scattering matrix is $\Braket{\alpha|\alpha'}=N_\mathbf{k}^{-1}\sum_s\theta^\alpha_s\theta^\alpha_{s'} = \delta_{\alpha,\alpha'}$, i.e., normalized to unit length over the discrete sampling of the Brillouin zone.
Additionally, since the scattering matrix $\mathbf{A}$ and thereby $\boldsymbol{\tilde{\Omega}}$ are positive semi-definite as shown in the supplemental material, their eigenvalues must be real with all $1/\tau_\alpha\geq0$. 

We finally note that using only the diagonal terms of the scattering matrix yields the RTA, where quasiparticle lifetimes $\tau_s$ are given by $1/\tau_s=\tilde{\Omega}_{s,s'}\delta_{s,s'}$.

\subsection{Transport coefficients in the relaxon basis}

As established in~\cite{Simoncelli2020, Hardy1970}, the eigenvectors of $\tilde{\Omega}_{s,s'}$ have a well-defined parity so that it is possible to split the out-of-equilibrium population into odd (O) and even (E) parts of  $\delta\tilde{f}_s=\delta\tilde{f}^\mathrm{O}_s+\delta\tilde{f}^\mathrm{E}_s$, leading to two separated symmetrized BTEs,
\begin{align}
\dfrac{\mathbf{v}_s}{\sqrt{\bar{f}_s(1-\bar{f}_s)}}\cdot\left(\dfrac{\partial \bar{f}_s}{\partial \varepsilon_s}e\mathbf{E}\right)&=-\sum_{s'}\tilde{\Omega}_{s,s'}\delta\tilde{f}^\mathrm{O}_{s'}, \label{eq:BTE_odd} \\
\dfrac{\mathbf{v}_s}{\sqrt{\bar{f}_s(1-\bar{f}_s)}}\cdot\left(\left.\frac{\partial f^\mathrm{d}_s}{\partial \mathbf{u}}\right|_{\mathbf{u=0}}\cdot\nabla\mathbf{u}\right)&=-\sum_{s'}\tilde{\Omega}_{s,s'}\delta\tilde{f}^\mathrm{E}_{s'}, \label{eq:BTE_even}
\end{align}
which describe the system's response to the gradients of electrochemical potential and drift velocity, respectively.
It is easy to notice Eq.~\eqref{eq:BTE_odd} is the odd component  given that $\mathbf{v}_s$ and $\partial \bar{f}_s/\partial \varepsilon_s$ are odd and even, respectively, under the symmetry operation $\mathcal{O}_s=\pm \mathcal{O}_{-s}$, where the notation $-s\equiv(-\mathbf{k},n,\upsilon)$ is used.
In contrast, Eq.~\eqref{eq:BTE_even} is the even component, as it consists of a product of two odd functions, $\mathbf{v}_s$ and $\partial f^\mathrm{d}_s/\partial \mathbf{u}$.

To transform these into the relaxon representation, the out-of-equilibrium quasiparticle population in the symmetrized format $\delta \tilde{f}_s$ can be expressed in terms of a linear combination of $\theta^\alpha_s$~\cite{Hardy1970,Cepellotti2016}, which yields odd and even parts $\delta\tilde{f}^\mathrm{O}_s = \sum_{\alpha,i} c^i_\alpha\theta_s^\alpha E^i$ and $\delta\tilde{f}^\mathrm{E}_s = \sum_{\alpha,ij} c^{ij}_\alpha\theta_s^\alpha\nabla^ju_i$, respectively, using expansion coefficients $c^i_\alpha$ and $c^{ij}_\alpha$.
Eqs.~\eqref{eq:BTE_odd} and \eqref{eq:BTE_even} are then written in the relaxon basis, still separated into odd and even parts, 
\begin{align}
\sqrt{\beta\EuScript{E}}eV^i_\alpha &= \frac{c^i_\alpha}{\tau_\alpha}, \label{eq:relaxon_BTE_odd} \\
\sqrt{\beta\EuScript{D}^{ii}}W^{ij}_\alpha &= -\frac{c^{ij}_\alpha}{\tau_\alpha}, \label{eq:relaxon_BTE_even}
\end{align}
using two velocity components rotated into the relaxon basis, associated with charge $V^i_{\alpha}=N_\mathbf{k}^{-1}\sum_{s}\theta^\mu_s v^i_s \theta^\alpha_s$ and drift $W^{ij}_\alpha = N_\mathbf{k}^{-1}\sum_s\theta^{k^i}_{s}v_s^j\theta^{\alpha}_{s}$. Here, $\theta^\mu_s$ and $\theta^{k^i}_{s}$ are analytically-known eigenvectors of the scattering matrix associated with the conservation of charge and momentum, and $\EuScript{E}$ and $\EuScript{D}^{ii}$ are the charge compressibility and specific momentum. 

These equations can be solved numerically to compute electrical conductivity and viscosity, as for a kinetic theory of a gas of relaxons~\cite{Cepellotti2016,Simoncelli2020,Coulter2025}, by relating the out of equilibrium population to charge and momentum flux as 
$\mathbf{J}^\mathrm{e}=\boldsymbol{\sigma}\cdot\mathbf{E}=\frac{e}{N_\mathbf{k}\mathcal{V}_0}\sum_{s}\mathbf{v}_{s}\delta f_{s}$ and $\Pi_{ij}=-\sum_{kl}\eta_{ijkl}\nabla^l u_k=\frac{1}{N_\mathbf{k}\mathcal{V}_0}\sum_s \hbar k^i v_s^j\delta f_s$. This results in final expressions for conductivity and dynamic viscosity as,
\begingroup
\allowdisplaybreaks
\begin{align}
\sigma_{ij} &= \frac{e^2\EuScript{E}}{\mathcal{V}_0}\sum_\alpha V^\mu_{\alpha i}V^\mu_{\alpha j}\tau_\alpha, \label{eq:electron_conductivity} \\
\eta_{ijkl} &= \frac{\sqrt{\EuScript{D}^{ii}\EuScript{D}^{kk}}}{\mathcal{V}_0}\sum_{\alpha}W^{ij}_\alpha  W^{kl}_\alpha\tau_\alpha. \label{eq:electron_viscosity}
\end{align}
\endgroup
Because $\theta^\mu_s$ is even and the group velocity $\mathbf{v}_s$ has odd parity,  $V^i_\alpha$ is non-vanishing only for odd relaxon eigenvectors; likewise because $\theta^{k^i}_s$ is odd, the relaxon drift velocity $W^{ij}_\alpha$ is only nonzero for even relaxons.
As a result, odd and even relaxons distinctly contribute to conductivity and viscosity, respectively~\cite{Simoncelli2020}, enabling us to separate odd and even eigenvectors for separate analysis.

A final useful transport quantity is the kinematic viscosity $\boldsymbol{\nu}$, defined as the ratio of the dynamic viscosity to the fluid density,
\begin{equation}\label{eq:kinematic_viscosity}
\nu_{ijkl} = \frac{\eta_{ijkl}}{\rho_\mathrm{m}} = \frac{\eta_{ijkl}}{n_\mathrm{e}\overline{m^*}m_\mathrm{e}},
\end{equation}
where $\rho_\mathrm{m}$ and $\overline{m^*}$ are the mass density and average effective mass of electrons, respectively, and $n_\mathrm{e}$ is the carrier concentration.
Specifically, $\overline{m^*}$ is evaluated by performing the Fermi-surface average of the mode-dependent effective mass $m^*_\mathrm{e}$, weighted by the quasiparticle distribution functions and group velocities which are crucial for transport properties.
Unlike dynamic viscosity, which describes the fluid's internal resistance to flow, kinematic viscosity can be thought of as a measure of how easily a fluid can move under the influence of external fields relative to its density.


\begin{figure*}[t!]
\centering
\includegraphics[width=0.99\linewidth]{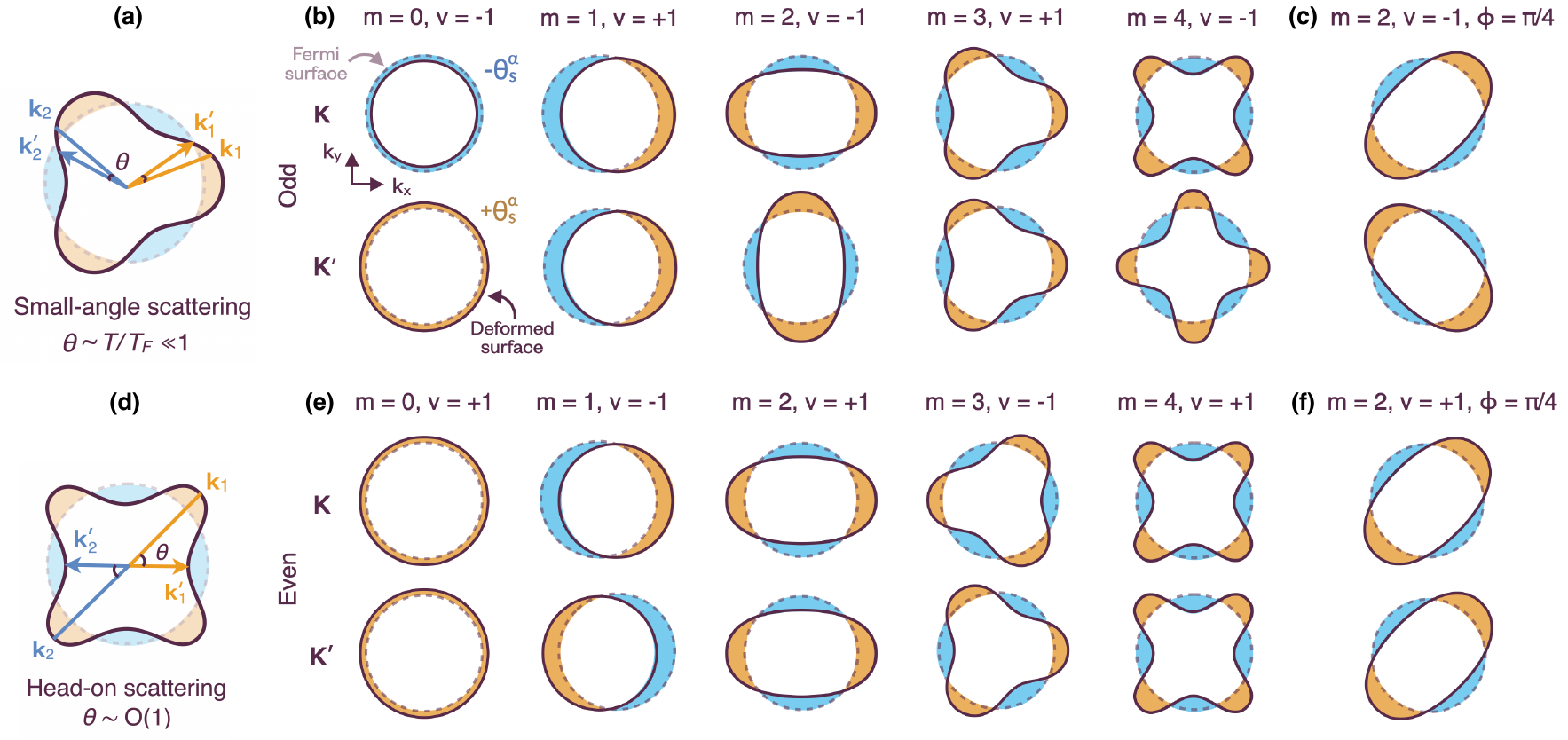}
\caption{\textbf{Angular harmonic relaxon modes contributing to charge transport in graphene.} El-el collisions in 2D systems are primarily momentum-conserving, either small-angle or head on scattering as demonstrated in (a) and (d) respectively. Because head-on scattering involves initial and final states with opposite momentum, $\mathbf{k}_1 = -\mathbf{k}_2$, it can only relax even modes contributing to transport. This leads to a separation of timescales of odd and even angular harmonic modes, shown in (b,c) and (e,f) respectively, where dashed gray lines represent the equilibrium Fermi surface, solid deep purple lines represent the deformed out-of-equilibrium population associated with a given mode, and blue and orange represent a decrease or increase in population. (c,f) demonstrate a variation of the $m=2$ odd (c) and even (f) modes with a phase shift to the angular harmonics, rotating the around the Fermi surface. }
\label{fig:harmonics}
\end{figure*}

\section{Results}

\subsection{Tomographic dynamics in doped graphene}

For a 2D electron gas, these collective relaxon modes are analytically known to be angular harmonics of the Fermi surface with an order $m$~\cite{Ledwith2019a,Ledwith2019b,Kryhin2025,Hofmann2023}. In graphene, the existence of two unique circular Fermi surfaces around the $\mathrm{K}$ and $\mathrm{K}'$ points provides an extra degree of freedom, $\mathrm{v}$, a valley index which tells us if there is an overall sign difference between the harmonics at the K and $\mathrm{K}'$ points, as well as a phase shift, $\phi$, a rotation of the harmonic around the Fermi surface.
Possible modes for graphene are shown schematically in Fig.~\ref{fig:harmonics}, where dashed gray lines are the equilibrium surface, solid dark purple lines represent the non-equilibrium deformation, and blue and orange areas indicate increased or decreased electron population.

Figs.~\ref{fig:harmonics}(a) and (d) show two prominent types of el-el scattering in 2D systems~\cite{Gurzhi1995,Gurzhi1995b,Ledwith2019a,Ledwith2019b}.
Most el-el collisions are small-angle, momentum-conserving scattering, which can relax even or odd distributions, as in Fig.~\ref{fig:harmonics}(a).
However, head-on scattering processes, as in Fig.~\ref{fig:harmonics}(d), which involve incident electrons with opposite initial ($\mathbf{k}_1 = -\mathbf{k}_2$) and final ($\mathbf{k}'_1 = -\mathbf{k}'_2$) momenta, can relax only even distributions.
For 2D electron gases, these effects result in a separation of relaxation timescales of even and odd modes as well as the emergence of the tomographic regime.

Fig.~\ref{fig:harmonics}(b) shows odd harmonic modes up to $m=4$, with the Fermi surfaces around the $\mathrm{K}$ and $\mathrm{K}'$ points depicted in the top and bottom rows, respectively, while Fig.~\ref{fig:harmonics}(e) shows their counterparts for the possible even modes up to $m=4$.
Figs.~\ref{fig:harmonics}(c) and (f) provide an example of possible phase-shifted $\phi=\pi/4$ equivalents of the quadrupolar $m=2$ mode for the odd (c) $\mathrm{v}=-1$ and even (f) $\mathrm{v}=1$ cases.
The $m=0$ modes are zero eigenmodes of the scattering matrix and do not contribute to transport, corresponding to the local equilibrium distributions. 
The $m = 1, \mathrm{v} = +1$ mode, the momentum eigenvector $\theta^{k^i}_{s}$, will also appear as a zero eigenmode of the scattering matrix if electron collisions conserve crystal momentum~\cite{Hardy1970}, signaling the possibility for electron hydrodynamic transport.

\begin{figure*}[th!]
\centering
\includegraphics[width=0.99\linewidth]{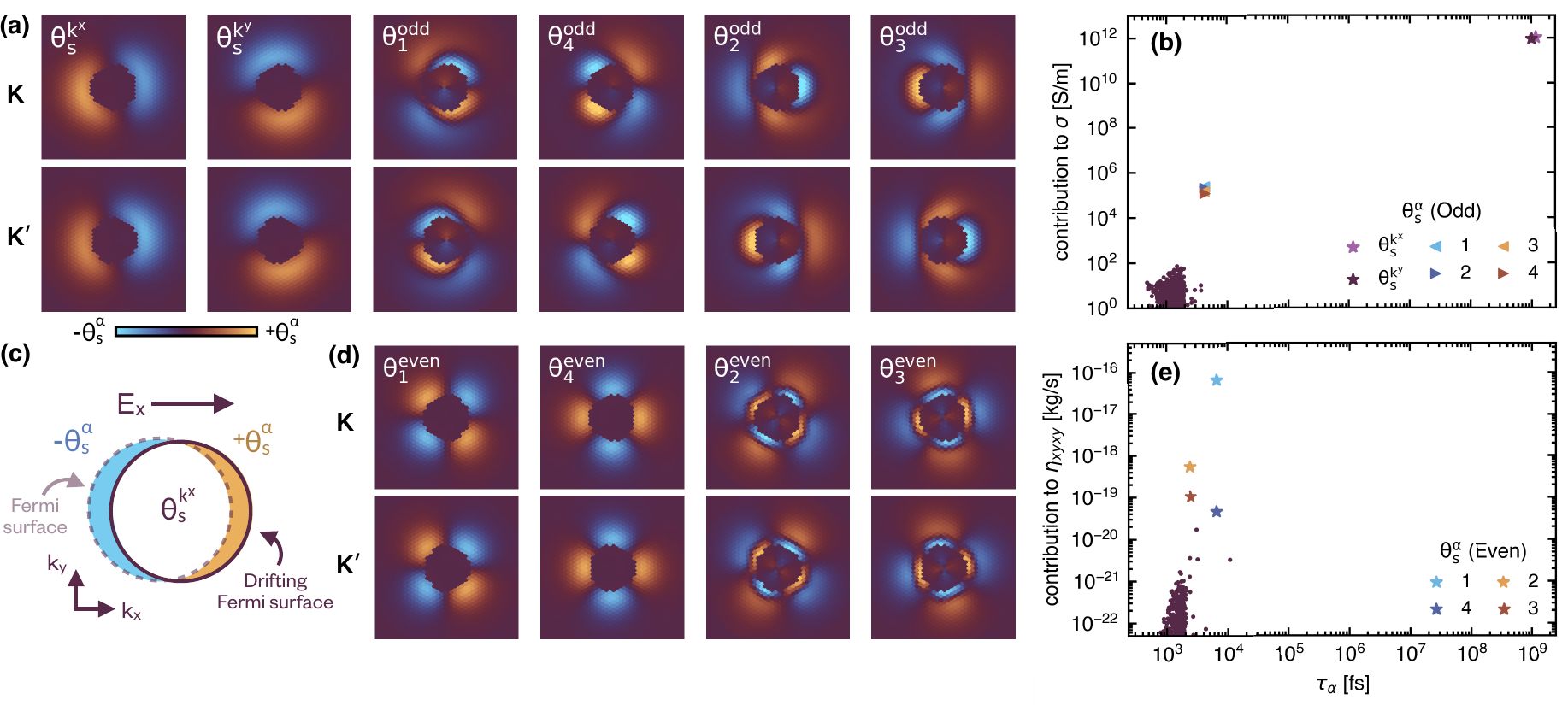}
\caption{\textbf{Relaxon contributions to conductivity and shear viscosity at room temperature.} The dominant relaxon modes of electron-doped graphene ($n_\mathrm{e}=1 \times 10^{12}$ cm$^{-2}$) at 300 K are visualized in (a) for conductivity and (d) for dynamic shear viscosity, plotted for a range of $0.007$ \r{A}$^{-1}$ around the surfaces at $\mathrm{K}$ (top rows) and $\mathrm{K}'$ (bottom rows). (c) Shows a schematic of the momentum eigenvector corresponding to numerical results in the leading two eigenvectors of (a). Contributions to the conductivity (b) and dynamic shear viscosity (e) from each relaxon as a function of $\tau_\alpha$ are represented by purple points in (b) and (e). The eigenvectors plotted in (a,d) correspond to specific markers in the legend of (b,e). Contributions to $\sigma$ are averaged over $\sigma_{xx}, \sigma_{yy}$, and eigenvectors are normalized to unit length, making color bar units arbitrary.}
\label{fig:RT_relaxons}
\end{figure*}

\subsection{Room-temperature relaxon analysis}

We can probe hydrodynamic and tomographic regimes in graphene by numerically evaluating the decay timescales of these even and odd modes using our first-principles framework.
Related experiments have reported electron hydrodynamics up to 200-300~K~\cite{Bandurin2016,Kumar2017,Berdyugin2019,Sulpizio2019,Zeng2024,Kumar2022,Palm2024}.
For electron-doped graphene with $n_\mathrm{e}=1 \times 10^{12}$ $\mathrm{cm}^{-2}$ at 300 K, we show in Figs.~\ref{fig:RT_relaxons}(b) and (e) the relaxon mode contributions to the in-plane averaged conductivity $\sigma$ and shear viscosity $\eta_{xyxy}$ as a function of their relaxation times $\tau_\alpha$, with the corresponding dominant modes plotted in Figs.~\ref{fig:RT_relaxons}(a) and (d), respectively, where a region of $\pm 0.007$ \r{A}$^{-1}$ in the $x$ and $y$ directions around the Fermi surfaces at the $\mathrm{K}$ and $\mathrm{K}'$ points is visualized.

In Fig.~\ref{fig:RT_relaxons}(b), we can see that $\sigma$ is overwhelmingly dominated by the extremely long-lived momentum eigenvectors \drift ($i=x,y$), which are shown schematically in Fig.~\ref{fig:RT_relaxons}(c) and numerically in the first two columns of Fig.~\ref{fig:RT_relaxons}(a), i.e., the dipolar-like deformation of Fermi surface.
Correspondingly, these relaxons have very small eigenvalues and are approaching, though not yet reaching, zero-eigenvalue modes of the scattering matrix.
This is consistent with expectations for graphene: a very small Fermi surface strongly suppresses momentum-dissipating Umklapp el-el scattering events even up to high temperatures, while the broadening of the Fermi surface opens additional phase space and allows some momentum-dissipating processes to occur.
Furthermore, Figs.~\ref{fig:RT_relaxons}(a) and (b) also show the next four largest and nearly degenerate contributors to the conductivity.
These modes resemble a superposition of the $m=2$ and $m=4$ modes, but having an odd character due to a $\mathrm{v}$ index sign change between the $\mathrm{K}$ and $\mathrm{K}'$ valleys.

Likewise, Fig.~\ref{fig:RT_relaxons}(e) shows that the dynamic shear viscosity $\eta_{xyxy}$ is dominated by two $m=2$ eigenvectors of quadrupolar-like deformation of the Fermi surface, which are rotated $\pi/4$ relative to each other.
The two largest modes are non-degenerate in terms of their contributions, whose alignments maximize overlap with the relaxon velocity tensor, $k^iv^j$, as expected from Eq.~\eqref{eq:electron_viscosity}.
By comparing the relaxation timescales associated with conductivity and viscosity, we find that the remaining even and odd modes relax on essentially the same timescale, which indicates that the tomographic regime is not present in our room-temperature calculations.

\begin{figure*}[t!]
\centering
\includegraphics[width=\linewidth]{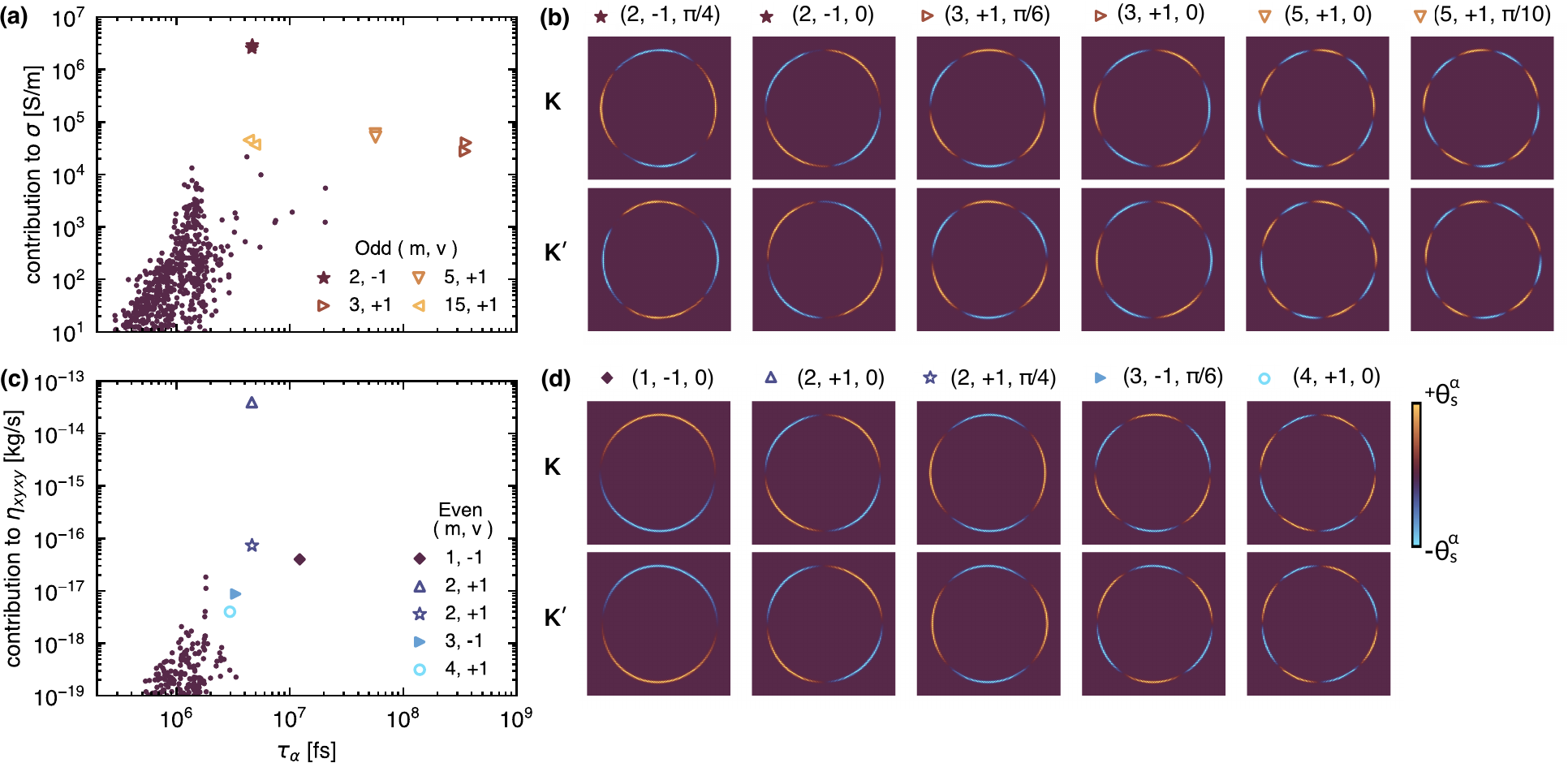}
\caption{\textbf{Relaxon contributions to conductivity and shear viscosity at 8~K.} Contributions to conductivity (a) and dynamic shear viscosity (c) from each relaxon mode as a function of $\tau_\alpha$ are represented by purple points in (a,c). These relaxon eigenvectors are visualized in (b) for conductivity and (d) for viscosity, with the Fermi surface near the $K$ and $K'$ points plotted in the top and bottom rows of (b,d), and eigenmodes correspondingly labeled by angular harmonic indices ($m,v,\phi$) and a marker corresponding to the legend of (a,c). Contributions to $\sigma$ are averaged over $\sigma_{xx}, \sigma_{yy}$, and eigenvectors are normalized to unit length, making color bar units arbitrary.} 
\label{fig:low_temperature_relaxon}
\end{figure*}

\subsection{Low-temperature relaxon analysis} 
We perform the same investigation of the relaxon modes at low temperature.
At 8~K, the momentum eigenvectors are zero modes within numerical precision ($\tau_\alpha \approx 10^{20}$ fs). We therefore focus our analysis on the remaining eigenvectors. 
In Figs.~\ref{fig:low_temperature_relaxon}(a) and (c), we again present the contribution of each relaxon to the in-plane averaged conductivity and shear viscosity as a function of their lifetimes $\tau_\alpha$, with the dominant modes  (excluding the momentum eigenvectors)  further visualized in Figs.~\ref{fig:low_temperature_relaxon}(b) and (d), respectively, using the notations ($m,\mathrm{v},\phi$).
Fig.~\ref{fig:low_temperature_relaxon} (a) and (b), we find that the quadrupolar $\mathrm{v}=-1$ eigenmodes, marked by purple stars in (a), make the second largest contribution to $\sigma$.
However, the longest-lived modes are the odd angular harmonics $m=3,5,...$, marked by open orange triangles, consistent with past work on tomographic transport. 
In the case of the viscosity, we find that as anticipated by past works, that the leading contribution to the electron viscosity is the quadrupolar $m=2,\mathrm{v}=+1$ mode, marked by an open blue triangle in Fig.~\ref{fig:low_temperature_relaxon}(c).
In this case, the longest lived mode is also a kind of odd $m$ harmonic, the dipolar $m=1, \mathrm{v}=-1$ even mode, though it makes orders of magnitude smaller contribution to the viscosity than the quadrupolar mode.
Similarly, small contributions are made by the next few slightly longer lived modes, a $m=3,\mathrm{v}=-1$ mode marked by a closed triangle, and the $m=4, \mathrm{v}=+1$ mode marked by an open circle.
Overall, Fig.~\ref{fig:low_temperature_relaxon}(a) and (c) demonstrate that relaxation times associated with odd $m$ angular harmonics are separated in decay time by several orders of magnitude from the rest, as one would expect in a tomographic regime of transport.
%
%
\begin{figure}[th!]
\centering
\includegraphics[width=0.97\linewidth]{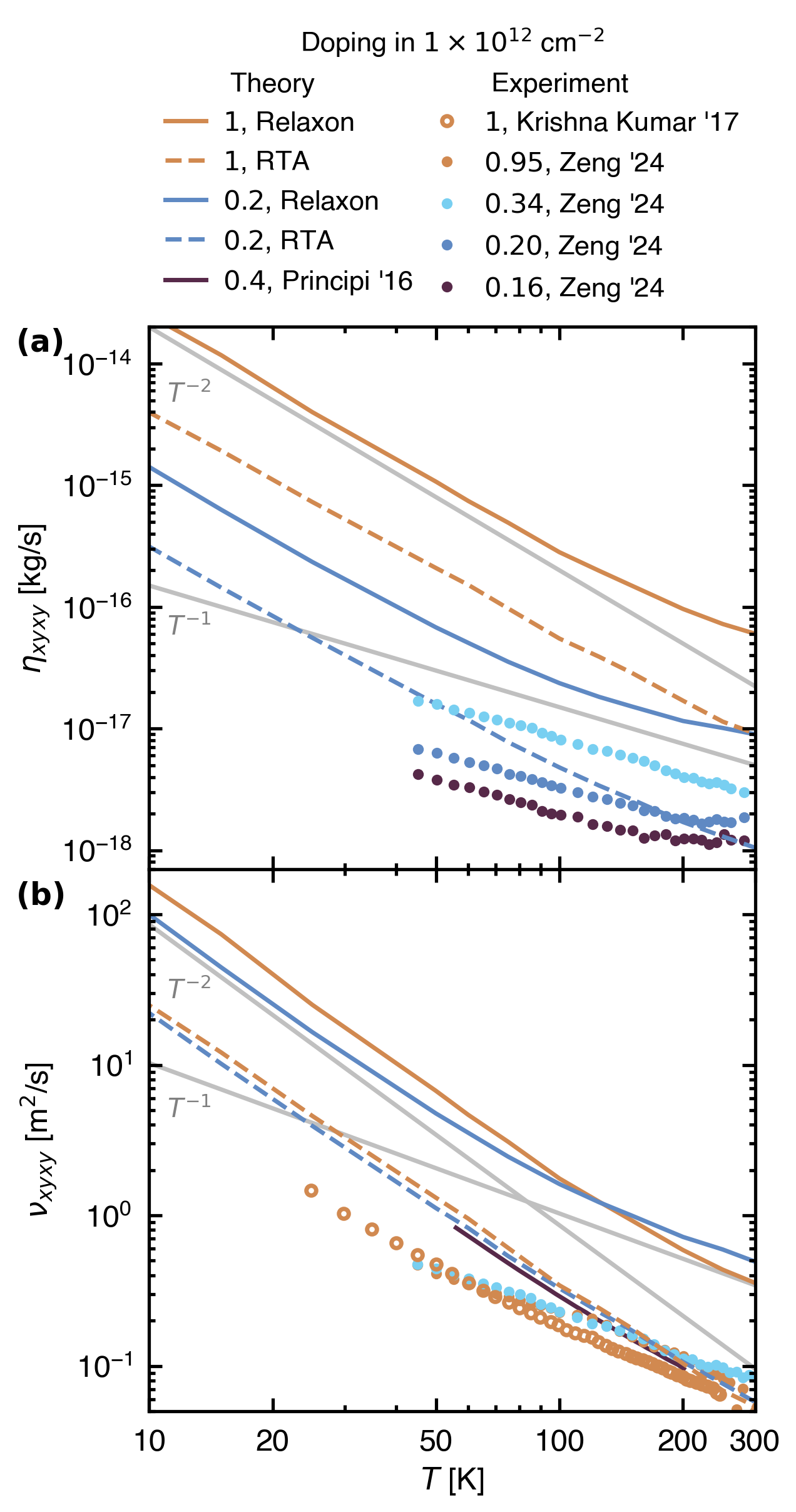}
\caption
{\textbf{Temperature-dependent shear viscosity of doped monolayer graphene.}
(a) Dynamic ($\eta_{xyxy}$) and (b) kinematic ($\nu_{xyxy}$) shear viscosities from the RTA (dashed lines) and relaxon (solid lines) solutions, compared with experimental data from Krishna Kumar et al.~\cite{Kumar2017} and Zeng et al.~\cite{Zeng2024} as well as previous theoretical calculations by Principi et al.~\cite{Principi2016}.
The gray solid lines show $T^{-2}$ and $T^{-1}$ scaling for the guide eyes.
}
\label{fig:transport_coeffs}
\end{figure}

\subsection{Temperature-dependent viscosity}
Finally, we calculate temperature-dependent electrical viscosities within the RTA and relaxon formalisms.
As noted in Appendix~\ref{app:electron_viscosity_sym}, the hexagonal symmetry of graphene means the fourth-rank dynamic viscosity tensor $\eta_{ijkl}$ only has two independent components ($i,j,k,l\in\{x,y\}$): the longitudinal $\eta_{xxxx}$ and shear $\eta_{xyxy}$ viscosities.
We focus on how the dynamic and kinematic shear viscosities scale with temperature; fit exponents of the shear viscosities over high, low, and full temperature ranges are summarized in Appendix Table~\ref{tab:fit_visco}. 
Figs.~\ref{fig:transport_coeffs}(a) and (b) show the temperature-dependent dynamic and kinematic shear viscosities, $\eta_{xyxy}$ and $\nu_{xyxy}$, respectively, obtained from both the relaxon and RTA solutions for carrier concentrations $n_\mathrm{e}=1\times10^{12}$~cm$^{-2}$ and $n_\mathrm{e}=2\times10^{11}$~cm$^{-2}$, whereas the corresponding longitudinal components (i.e., $\eta_{xxxx}$ and $\nu_{yyyy}$) are further presented in Appendix~\ref{app:visc} Fig.~\ref{fig:longitudinal_visc} for future experimental verification.
The ideal $T^{-1}$ and $T^{-2}$ scaling (gray lines) are also illustrated in the plots for comparison.
As can be seen from Fig.~\ref{fig:transport_coeffs}(a), the relaxon solution for $n_\mathrm{e}=1\times10^{12}$~cm$^{-2}$ (solid orange line) yields a $\sim T^{-1.845}$ dependence of $\eta_{xyxy}$ over our full $T$ range. 
However, the scaling fit varies across the range. At low temperatures ($<$75~K), $\eta_{xyxy}\sim T^{-1.964}$, while for high-$T$ ($>$100~K), scales as $\sim T^{-1.425}$ .
For a lower concentration of $n_\mathrm{e}=2\times10^{11}$~cm$^{-2}$, the $\eta_{xyxy}$ relaxon results (solid blue line) produce an approximately $T^{-2}$ behavior over the total and low-$T$ ranges, but scales sub-linearly as $\sim T^{-0.876}$ in the high-$T$ region.
For the RTA calculations, denoted by the dashed lines in Fig.~\ref{fig:transport_coeffs}(a), $\eta_{xyxy}$ scales similarly to the relaxon solution except for high-$T$ at $n_\mathrm{e}=2\times10^{11}$~cm$^{-2}$, where we observe a $\sim T^{-1.391}$ dependence.
Correspondingly, Fig.~\ref{fig:transport_coeffs}(b) shows the related kinematic shear viscosity $\nu_{xyxy}$ of doped graphene for the two typical carrier concentrations.
As $\nu_{xyxy}$ differs from $\eta_{xyxy}$ only by a factor of electron mass density $\rho_m$, defined in Eq.~\eqref{eq:kinematic_viscosity}, the scaling behavior of $\nu_{xyxy}$ is very similar to $\eta_{xyxy}$ (see Appendix Table~\ref{tab:fit_visco} for comparison).
The temperature dependence of our $\eta_{xyxy}$ at the RTA level is also consistent with the previous analytical results by Principi et al.~\cite{Principi2016}.
Additionally, a crossover of $\nu_{xyxy}$ occurs at $\sim$130~K for two carrier concentrations due to the variation of cyclotron effective mass $m^*_{\mathbf{k}n}$ as a function of $T$.
While $\eta_{xyxy}$ increases with $n_\mathrm{e}$, $m^*_{\mathbf{k}n}$ at the higher $n_\mathrm{e}$ also becomes larger.

These results demonstrate two key trends.
First, at low temperatures, both solutions exhibit an approximate $T^{-2}$ scaling for the considered two carrier concentrations, consistent with Fermi liquid behavior.
Second, at higher temperatures, the temperature scaling changes, where the relaxons solution leads to a $\sim T^{-1}$ dependence for the lower-doping case.
This can be attributed to the crossover from Fermi liquid to Dirac fluid (i.e., electron-hole plasma) at lower concentrations and higher temperatures, creating an intermediate temperature regime that scales approximately as $T^{-1}$. For higher doping, the exponent in this crossover temperature regime is between quadratic and linear scaling.

To isolate the role of the scattering phase space in temperature scaling behavior, we perform additional viscosity calculations with the el-el interaction matrix elements $\Gamma$ set to 1, shown in Appendix Fig.~\ref{fig:gamma_1_viscosity} for the lower electron doping. We find that the temperature dependence of the viscosity remains unchanged, indicating that changes in the scattering phase space lead to the $T^{-2}$ to $T^{-1}$ behavior with increasing temperatures. 
We note that Ref.~\cite{Thuillier2025} reports a similar low-temperature $T^{-2}$ viscosity scaling using an analogous calculation of a model system where the quadrupolar mode dominates viscosity.

Beyond the scaling behavior, we compare the overall magnitude of our results to experimental shear viscosities at various carrier concentrations from Refs.~\cite{Kumar2017,Zeng2024}.
Our viscosities in Fig.~\ref{fig:transport_coeffs}(a) increase with doping concentration, which is consistent with experiments~\cite{Zeng2024}.
This is because strong free carrier screening at high doping concentrations suppresses el-el interactions, thereby increasing carrier lifetimes.
We find that the exact solution from relaxons increases the calculated viscosities by almost an order of magnitude, highlighting the importance of going beyond the RTA for electron hydrodynamics.

Overall, we predict a more viscous electron fluid in graphene than available experimental results.
This difference may arise because viscosity is not directly measured, but extracted from quantities such as the viscous contribution to superballistic conductance~\cite{Guo2017} or magnetoresistance in a Corbino disk~\cite{Shavit2019} using hydrodynamic models.
The use of different methods has been shown to produce somewhat different results.
For example, the extraction via superballistic conductance~\cite{Kumar2017} does not exhibit the same $\sim T^{-1}$ dependence as observed in recent experiments using the Corbino geometry~\cite{Zeng2024}.
Some of these techniques use the RTA~\cite{Guo2017,Shavit2019}, which we show is not sufficient.
The electronic properties of graphene used in models for extraction of shear viscosities, such as on the value of Fermi velocity, can also result in meaningful differences.
This is evident in Eq.~\eqref{eq:electron_viscosity}, where the viscosity involves a factor of the velocity squared.
To illustrate the influence of the band structure of graphene on the viscosity, we show in Appendix~\ref{app:visc} Fig.~\ref{fig:PBE_visc} the dynamic and kinematic shear viscosities calculated with the PBE band structure.
These PBE-level predictions of $\eta_{xyxy}$ at $n_\mathrm{e}=2\times10^{11}$ cm$^{-2}$ better reproduce both the magnitude and temperature dependence of Zeng et al.'s measured data at the close $n_\mathrm{e}=3.4\times10^{11}$~\cite{Zeng2024}.
As shown in Appendix Fig.~\ref{fig:ED_bands}, the PBE functional underestimates the slope of Dirac cones, with $v_\mathrm{F} \approx  0.83\times10^6$ m/s, much lower than in measurements (i.e. $1.1\times10^6$ m/s~\cite{Zhang2005}), whereas our $GW$ quasiparticle band structure gives an enhanced $v_\mathrm{F}$ of $1.19\times10^6$ m/s; current models often choose $1\times10^6$ m/s.
Furthermore, the Fermi velocity of graphene depends on the carrier concentration of samples, which diverges logarithmically at the charge neutrality point~\cite{Elias2011}; the use of a constant $\sim10^{6}$ m/s could limit the accuracy of the extracted viscosities.
The dielectric matrix used in calculations is similarly doping-dependent. This may also explain the slightly larger doping effects on our calculated $\nu_{xyxy}$, especially for the results from relaxons, whereas experimental measurements as in~\cite{Zeng2024} do not exhibit a pronounced doping-dependent viscosity.
Beyond differences with viscosity extraction techniques, there is a potential difference between what we calculate and the actual conditions of experimental samples, as the strength of screening in experiment may vary due to the presence of a substrate or the encapsulation by hexagonal boron nitride, as well as the fact that screening depends on accurate knowledge of carrier concentration.

Finally, while this work focuses on the viscosity, our first-principles framework can also be applied to predict el-el limited resistivities.
To demonstrate this capability, we show in Appendix~\ref{app:rho} Fig.~\ref{fig:extended_rho} the temperature-dependent resistivity $\rho$ again for $2\times10^{11}$ and $1\times10^{12}$ cm$^{-2}$ doping, where the dashed and solid lines represent the results obtained within RTA and momentum RTA (MRTA) respectively. The details of calculating transport properties within the MRTA can be found in supplemental material section~8.
The resistivity results from relaxons are absent in Appendix~\ref{app:rho} Fig.~\ref{fig:extended_rho} because the two extremely long-lived momentum eigenvectors \drift, as shown in Figs.~\ref{fig:RT_relaxons} and \ref{fig:low_temperature_relaxon}, lead to a nearly vanishing $\rho$.
The lifetime of these modes should become finite in real devices due to even a slight amount of momentum-relaxation via phonons, boundaries, or impurities.
From these calculations, we observe similar scaling behavior between the calculated and measured resistivities from Krishna Kumar et al.~\cite{Kumar2017} and Bolotin et al.~\cite{Bolotin2008}.  

\section{Conclusions}
The impact of this work is twofold; we demonstrate the major methodological advancement of electron-electron scattering and transport predictions, and through its application, provide a detailed microscopic picture of the tomographic regime of transport in doped graphene. 

From our first-principles formalism for the efficient calculation of ab-initio el-el scattering by Wannier interpolation of the two-particle interaction matrix elements, we solve the linearized BTE via the relaxon formalism and investigate the relaxation dynamics of the collective modes contributing to the electrical conductivity and viscosity. We observe a separation of even and odd angular harmonics at low temperature, demonstrating the emergence of the tomographic regime of transport.  

Despite this separation of odd-even mode relaxation dynamics, calculations of the viscosity as a function of temperature show a $T^{-2}$ scaling behavior at low temperatures. At higher temperatures, scaling between $T^{-2}$ and $T^{-1}$ appears, with the exact behavior dependent on carrier concentration and temperature range.
These calculations demonstrate important electronic structure considerations for models used to extract viscosities, including sensitivity to the Fermi velocity and the importance of an exact solution to the BTE, which increases predicted viscosity by an order of magnitude.  

Perhaps most importantly, our technique for Wannier interpolation of the el-el interaction matrix elements is widely applicable, 
enabling efficient \textit{ab-initio} calculations where el-el scattering plays a central role, including transport effects, optical properties, and ultrafast carrier dynamics, such as Auger recombination and carrier multiplication, improving predictive ability for next-generation material development. 

\section*{Acknowledgments}
The authors would like to thank Andrea Ferretti, Alberto Guandalini, Philip Kim, Leonid Levitov, and Daniele Varsano for helpful discussion.
This work is supported by the Sinergia project of the Swiss National Science Foundation (Grant No.~CRSII5\_189924) and the NCCR MARVEL funded by the Swiss National Science Foundation (Grant No.~205602).
C.L. acknowledges the Royal Society Newton International Fellowship (Grant No. NIF/R1/1251304).
The Flatiron Institute is a division of the Simons Foundation.

\section*{Code availability}
The codes \texttt{Quantum ESPRESSO}, \texttt{Yambo}, \texttt{Wannier90}, and \texttt{Phoebe} used in this study are all open-source software, available on their respective websites.
We employed an in-house customized version of \texttt{Yambo} and \texttt{Phoebe} with the additional computational
capabilities discussed in this work, which are available from the corresponding authors upon reasonable request.

\raggedbottom
\pagebreak
\appendix
\section{First-principles methodology}\label{app:calculations}
The DFT calculations have been performed using the \texttt{Quantum} \texttt{ESPRESSO}~\cite{Giannozzi2009,Giannozzi2017} package.
We adopt the Perdew--Burke--Ernzerhof (PBE)~\cite{Perdew1996} form of the generalized gradient approximation (GGA) to describe the exchange-correlation effects of electrons and norm-conserving pseudopotentials from \textsc{PseudoDojo} library~\cite{vanSetten2018} to model electron–ion interactions.
The kinetic energy cutoff for wave functions is set to 90~Ry with a multiple of 4 for charge densities, and an electronic grid of $36\times36\times1$ is used for the Brillouin zone integral with the cold smearing~\cite{Marzari1999} of 0.02~Ry.
To eliminate spurious long-range interactions in the out-of-plane direction of monolayer graphene, we apply a vacuum five times the in-plane lattice constant with the Coulomb truncation technique~\cite{Sohier2017b}.
Our optimized lattice constant of undoped monolayer graphene at the PBE level is 4.6608~Bohr.

We employ the \texttt{Yambo} code~\cite{Marini2009,Sangalli2019} to conduct $G^0W^0$ and related MBPT calculations.
The key quantity is the dynamical screened Coulomb potential $W(\omega)$ whose frequency ($\omega$) dependence is obtained within the plasmon-pole approximation for $G^0W^0$, and a further static approximation is adopted for el-el matrix elements.
Similar to the DFT setup, the bare Coulomb interaction of graphene is truncated in a slab geometry~\cite{Rozzi2006,Guandalini2023b} to remove spurious interactions between replicas in the out-of-plane direction.
To speed up the convergence of the dielectric matrix in the long-wavelength limit with respect to the Brillouin zone sampling, the so-called $W$-average method~\cite{Guandalini2023b} is further adopted, which combines a Monte Carlo integration with an interpolation scheme to represent $W$ between the calculated grid points.
An dense electronic grid of $120\times120\times1$ is used to ensure the convergence of response functions with respect to the Brillouin zone integral.
Moreover, one difficulty in performing MBPT calculations for gapless systems is the inclusion of intraband transitions, which is not present in semiconductors.
In our simulations of graphene, we take into account the intraband contribution to irreducible polarizability in the long-wavelength limit using an analytic expression derived from the Dirac cone model~\cite{Ando2006,Hwang2007b,Sohier2015} whose parameterization depends on the Fermi velocity $v_\mathrm{F}$ only.
This treatment for including the intraband contribution has been successful in the recent $GW$ calculations of graphene~\cite{Guandalini2024}, and we set $v_\mathrm{F}=0.8295\times10^6$ m/s based on the PBE Dirac cone dispersion.
In all MBPT calculations, we use a kinetic energy cutoff of 10 Ry for the size of the dielectric matrix and include 200 bands in the sum-over-states of the response functions and the correlation part of $GW$ self-energy, which guarantees the convergence of quasiparticle energies within 5~meV.
Particularly, to accelerate the convergence of quasiparticle band structure, we have employed the scheme of Bruneval and Gonze~\cite{Bruneval2008,Sangalli2019} to reduce the number of empty states required in the correlation part of the $GW$ self-energy.
When many-body effects are small, the correction of the $GW$ self-energy $\Sigma^{GW}(\omega)$ can be treated as a perturbation to the Kohn--Sham (KS) eigenvalues $\varepsilon^\mathrm{KS}_{\mathbf{k}n}$, leaving the KS wave functions $\ket{\mathbf{k}n}$ unchanged.
Finally, the quasiparticle energies $\varepsilon^{GW}_{\mathbf{k}n}$ of graphene within the $G^0W^0$ approximation are obtained from the linearized quasiparticle equation as a one-shot correction,
\begin{align}
\varepsilon^{GW}_{\mathbf{k}n} &= \varepsilon^\mathrm{KS}_{\mathbf{k}n} + Z_{\mathbf{k}n}\Braket{\mathbf{k}n|\Sigma^{GW}(\varepsilon^\mathrm{KS}_{\mathbf{k}n})-V^\mathrm{xc}|\mathbf{k}n}, \label{eq:GW_corr_1st} \\
Z_{\mathbf{k}n} &= \left[ 1 - \Braket{\mathbf{k}n|\dfrac{\partial\Sigma^{GW}(\omega)}{\partial\omega}|\mathbf{k}n}\bigg|_{\omega=\varepsilon^\mathrm{KS}_{\mathbf{k}n}} \right]^{-1}, \label{eq:Z_fac}
\end{align}
where $Z_{\mathbf{k}n}$ is known as the quasiparticle renormalization factor ranging from 0 and 1, and $V^\mathrm{xc}$ is the exchange-correlation potential.

\section{Electron-electron interaction matrix elements}
\label{app:ee_interaction_mat_els}
Within the framework of MBPT, the el-el interaction kernel is a four-point vertex function $\Gamma$, which can be formally introduced via the bounded part of the two-particle Green's function.
As demonstrated in supplemental material section~1, such a vertex function $\Gamma$ follows the equation of motion known as the Bethe--Salpeter equation (BSE)\cite{Stefanucci2013}. 
\begin{align}
\Gamma(1,2;1',2')&=\Xi(1,2;1',2')+\int\mathrm{d}3\mathrm{d}4\mathrm{d}5\mathrm{d}6 \nonumber \\
&\times\Xi(1,4;1',3)G(3,6)G(5,4)\Gamma(6,2;5,2'), \label{eq:BSE_Gamma}
\end{align}
where $G$ and $\Xi$ are the single-particle Green's function and the irreducible BSE kernel with the numbers denoting a combined four-dimensional space-time coordinate.
It is straightforward to see that the vertex function $\Gamma$ is reducible and obtained via the self-consistent solution of Eq.~\eqref{eq:BSE_Gamma}, describing the complete interactions among quasiparticles.
While the exact form of the irreducible vertex function $\Xi$ is unknown due to the many-body nature of electron correlation, it is common to approximate it in terms of the $GW$ self-energy, which reads~\cite{Martin2016}
\begin{align}
\Xi(1,2;1',2')=&-i\delta(1,1')\delta(2,2')v_\mathrm{c}(1,2') \nonumber \\
&+i\delta(1,2')\delta(2,1')W(1^+,1'), \label{eq:BSE_kernel}
\end{align}
where $\delta$ and $v_\mathrm{c}$ are the Kronecker delta function and bare Coulomb potential, respectively.
Physically, the first and second terms on the right-hand side of Eq.~\eqref{eq:BSE_kernel} represent the bare direct interactions and the screened exchange interactions of quasiparticles, contributed from the Hartree and $GW$ self-energies, respectively.
Despite the success of the $GW$ approximation in the BSE kernel $\Xi$, it remains practically impossible to solve Eq.~\eqref{eq:BSE_Gamma} self-consistently and obtain the complete interaction vertex $\Gamma$.
As in earlier calculations of Auger recombination rates~\cite{Govoni2011,Kioupakis2015,Bushick2023}, rather than using the bare BSE kernel to represent $\Gamma$, a better approximation is
\begin{align}
\Gamma(1,2;1',2')\approx&-i\delta(1,1')\delta(2,2')W(1,2') \nonumber \\
&+i\delta(1,2')\delta(2,1')W(1^+,1'), \label{eq:Gamma_approx}
\end{align}
where the direct and exchange interactions of quasiparticles are both screened (see supplemental material section~1 for a simplified proof).
The results reflected in Eq.~\eqref{eq:Gamma_approx} are evident from a diagrammatic point of view: an infinite summation of bare interactions leads to the dressed, screened interactions, analogous to summing up dressed irreducible skeleton diagrams~\cite{Stefanucci2013}.
Finally, the matrix elements of the effective quasiparticle interactions $\Gamma$ are calculated as $\Gamma^{\mathbf{k}_3n_3,\mathbf{k}_4n_4}_{\mathbf{k}_1n_1,\mathbf{k}_2n_2}\equiv\Braket{\mathbf{k}_1n_1,\mathbf{k}_2n_2|i\Gamma|\mathbf{k}_3n_3,\mathbf{k}_4n_4}=D^{\mathbf{k}_3n_3,\mathbf{k}_4n_4}_{\mathbf{k}_1n_1,\mathbf{k}_2n_2}\delta_{\upsilon_1,\upsilon_3}\delta_{\upsilon_2,\upsilon_4}-X^{\mathbf{k}_3n_3,\mathbf{k}_4n_4}_{\mathbf{k}_1n_1,\mathbf{k}_2n_2}\delta_{\upsilon_1,\upsilon_4}\delta_{\upsilon_2,\upsilon_3}$, with $D$ and $X$ for direct and exchange interactions, respectively.
During a scattering event, the spin numbers ($\upsilon_1$, $\upsilon_2$, $\upsilon_3$ and $\upsilon_4$) must also be conserved between the incident and scattered quasiparticles, i.e., no spin flipping, which is further indicated by the two Kronecker delta functions.
Using the plane-wave ($\mathbf{G}$) basis, the direct interaction matrix elements read
\begin{align}
D_{\mathbf{k}_1n_1,\mathbf{k}_2n_2}^{\mathbf{k}_3n_3,\mathbf{k}_4n_4}&=\frac{1}{\mathcal{V}}\sum_{\mathbf{G,G'}}M^*_{n_3n_1}\left(\mathbf{k}_3,\mathbf{q},\mathbf{G}\right)W\left(\mathbf{q,G,G'}\right) \nonumber \\
&\times M_{n_2n_4}\left(\mathbf{k}_2,\mathbf{q},\mathbf{G'}\right)\delta_{\mathbf{k}_1,\mathbf{k}_3-\mathbf{q}}\delta_{\mathbf{k}_4, \mathbf{k}_2-\mathbf{q}}, \label{eq:4el_direct_mat}
\end{align}
where $\mathcal{V}$ is the system volume for the single-particle wave functions to be normalized, $\mathbf{q}=\mathbf{k}_3-\mathbf{k}_1=\mathbf{k}_2-\mathbf{k}_4$ is the momentum transfer with the two Kronecker delta functions for momentum conservation during the direct interactions of quasiparticles, and $M_{nm}(\mathbf{k},\mathbf{q},\mathbf{G})=\Braket{\mathbf{k}n|\mathrm{e}^{i(\mathbf{q+G})\cdot\mathbf{r}}|\mathbf{k-q}m}$ are the so-called screening matrix elements with the asterisk denoting the complex conjugate.
Physically, the matrix elements $D_{\mathbf{k}_1n_1,\mathbf{k}_2n_2}^{\mathbf{k}_3n_3,\mathbf{k}_4n_4}$ represent the coupling strength of the direct interactions between the initial two-particle state $(\mathbf{k}_1n_1,\mathbf{k}_2n_2)$ and the final state $(\mathbf{k}_3n_3,\mathbf{k}_4n_4)$, i.e. $\mathbf{k}_1n_1$ scattered into $\mathbf{k}_3n_3$ and $\mathbf{k}_2n_2$ scattered into $\mathbf{k}_4n_4$.
It is then straightforward to demonstrate that the relation $X_{\mathbf{k}_1n_1,\mathbf{k}_2n_2}^{\mathbf{k}_3n_3,\mathbf{k}_4n_4}=D_{\mathbf{k}_1n_1,\mathbf{k}_2n_2}^{\mathbf{k}_4n_4,\mathbf{k}_3n_3}$ holds, with the momentum conservation relation $\mathbf{q}=\mathbf{k}_4-\mathbf{k}_1=\mathbf{k}_2-\mathbf{k}_3$.
In this sense, we only need to access the full matrix elements of direct interactions in Eq.~\eqref{eq:4el_direct_mat}, and the matrix elements of exchange interactions can be readily obtained by swapping the two final states in the direct interactions.
Besides, we note that the static screening is employed in Eq.~\eqref{eq:4el_direct_mat}, which has been a common approximation in studying exciton properties~\cite{Rohlfing2000,Qiu2015} and carrier dynamics~\cite{Govoni2011,Kioupakis2015,Bushick2023}.
It is valid when the electronic plasma frequency is significantly larger than the binding energy of neutral excitations and is appropriate for graphene, where the effects of dynamical screening have been shown small~\cite{Guandalini2023,Guandalini2025}. 

The static dielectric matrix is used to construct the screened Coulomb potential $W$ for the calculations of el-el interaction matrix elements $\Gamma^{\mathbf{k}_3n_3,\mathbf{k}_4n_4}_{\mathbf{k}_1n_1,\mathbf{k}_2n_2}$.
These matrix elements are first evaluated on a coarse grid using Eq.~\eqref{eq:4el_direct_mat} and then interpolated onto a fine grid via the Wannier interpolation technique described in the ``Wannier interpolation of quasiparticle interactions'' of this section.
To simplify Wannier interpolation, the exchange interaction terms are neglected, and the total scattering amplitudes are approximated using Eq.~(S51) of supplemental material section~7.
Crucially, we have reconstructed the dielectric matrix of a coarse grid from the one computed on the $\mathbf{k}$-grid of $120 \times 120 \times 1$, thereby guaranteeing the convergence of the screened Coulomb potential on the Brillouin zone sampling at these coarse grid points.
In this situation, the coarse grid size must be commensurate with the fine $120\times120\times1$ grid, and we select the coarse grids to be $8\times8\times1$, $10\times10\times1$, $12\times12\times1$, $15\times15\times1$, and $20\times20\times1$.
We find that the transport properties of graphene have well converged with a coarse grid of $15\times15\times1$ or denser, and a coarse grid of $20\times20\times1$ is used for the calculations in this work.

\section{Wannier interpolation of quasiparticle interactions}
\label{app:wannier_interp}
A major challenge is that direct first-principles calculations of el-el matrix elements using MBPT are prohibitively expensive, significantly limiting the affordable electronic grid size.
Electronic transport properties are primarily governed by states within a few millielectron volts from the Fermi level, which necessitates a very fine sampling of the Brillouin zone to have sufficient states in this tiny energy window.
Such a bottleneck in evaluating $\Gamma^{\mathbf{k}_3n_3,\mathbf{k}_4n_4}_{\mathbf{k}_1n_1,\mathbf{k}_2n_2}$ on a dense $\mathbf{k}$-grid can be elegantly addressed by the Wannier interpolation technique, which represents one of the key advancements of this work.
The Wannier functions, defined in real space via a Fourier transform of Bloch functions~\cite{Marzari1997,Souza2001,Marzari2012}, offer an alternative representation for the electronic states of materials.
Notably, like molecule orbitals, Wannier functions are highly localized in real space.
Thanks to this spatial locality, they have been widely utilized in electronic structure calculations to interpolate Bloch states and many other electronic properties~\cite{Marzari2012}, achieving accuracy close or comparable to direct \textit{ab initio} methods.

The Wannier $w_m(\mathbf{r-R})=\Braket{\mathbf{r}|\mathbf{R}m}$ and Bloch functions $\psi_{\mathbf{k}n}(\mathbf{r})=\Braket{\mathbf{r}|\mathbf{k}n}$ are constructed as a pair of Fourier transforms in the momentum $\mathbf{k}$ and lattice vector $\mathbf{R}$ variables~\cite{Marzari1997,Souza2001,Marzari2012}:
\begin{align}
\Ket{\mathbf{R}m}&=\frac{1}{N_{\mathbf{k}}}\sum_{\mathbf{k}n}\mathrm{e}^{-i\mathbf{k}\cdot\mathbf{R}}U_{nm}(\mathbf{k})\Ket{\mathbf{k}n}, \label{eq:wannier_func} \\
\Ket{\mathbf{k}n}&=\sum_{\mathbf{R}m}\mathrm{e}^{i\mathbf{k}\cdot\mathbf{R}}U^\dagger_{mn}(\mathbf{k})\Ket{\mathbf{R}m} \label{eq:bloch_func},
\end{align}
where $U_{nm}(\mathbf{k})$ is a unitary gauge matrix with its complex conjugate $U^\dagger_{mn}(\mathbf{k})$.
The role of $U_{nm}(\mathbf{k})$ is to mix different Bloch manifolds for constructing the \textit{maximally localized Wannier functions}, since the Bloch states obtained from the diagonalization of the electronic Hamiltonian always contain an arbitrary phase which prevents the maximal localization of $w_m(\mathbf{r-R})$.
The unitary matrix $U_{nm}(\mathbf{k})$ is determined by minimizing the spatial spread of the Wannier functions, which can be obtained from the \texttt{Wannier90} code~\cite{Pizzi2020}, and full details can be found in Refs.~\cite{Marzari1997,Souza2001,Marzari2012}.
By applying Eq.~\eqref{eq:wannier_func}, the four-particle interaction vertex $\Gamma$ in Bloch representation can be recast in terms of the Fourier transform of its Wannier representation:
\begin{widetext}
\begin{align}
\Braket{\mathbf{k}_1n_1,\mathbf{k}_2n_2|i\Gamma|\mathbf{k}_3n_3,\mathbf{k}_4n_4}
=&\sum_{\mathbf{R}_1,\mathbf{R}_2,\mathbf{R}_3}\sum_{m_1,m_2,m_3,m_4}\mathrm{e}^{i(\mathbf{k}_3\cdot\mathbf{R}_3-\mathbf{k}_1\cdot\mathbf{R}_1-\mathbf{k}_2\cdot\mathbf{R}_2)}U_{n_1m_1}(\mathbf{k}_1) \nonumber \\
&\times U_{n_2m_2}(\mathbf{k}_2)\Braket{\mathbf{R}_1m_1,\mathbf{R}_2m_2|i\Gamma|\mathbf{R}_3m_3,\mathbf{0}m_4}U^\dagger_{m_3n_3}(\mathbf{k}_3)U^\dagger_{m_4n_4}(\mathbf{k}_4), \label{eq:Gamma_wannier_rep} \\
\Braket{\mathbf{R}_1m_1,\mathbf{R}_2m_2|i\Gamma|\mathbf{R}_3m_3,\mathbf{0}m_4} =& \frac{1}{N^3_{\mathbf{k}}}\sum_{\mathbf{k}_1,\mathbf{k}_2,\mathbf{k}_3}\sum_{n_1,n_2,n_3,n_4}\mathrm{e}^{-i(\mathbf{k}_3\cdot\mathbf{R}_3-\mathbf{k}_1\cdot\mathbf{R}_1-\mathbf{k}_2\cdot\mathbf{R}_2)}U^\dagger_{m_1n_1}(\mathbf{k}_1) \nonumber \\
&\times U^\dagger_{m_2n_2}(\mathbf{k}_2)\Braket{\mathbf{k}_1n_1,\mathbf{k}_2n_2|i\Gamma|\mathbf{k}_3n_3,\mathbf{k}_4n_4}U_{n_3m_3}(\mathbf{k}_3)U_{n_4m_4}(\mathbf{k}_4), \label{eq:Gamma_Bloch_rep}
\end{align}
\end{widetext}
where $\Braket{\mathbf{R}_1m_1,\mathbf{R}_2m_2|i\Gamma|\mathbf{R}_3m_3,\mathbf{0}m_4}$ is the four-particle interaction vertex in Wannier representation, and we have applied the translational invariance of the system as $\Braket{\mathbf{R}_1m_1,\mathbf{R}_2m_2|i\Gamma|\mathbf{R}_3m_3,\mathbf{R}_4m_4}=\Braket{\mathbf{R}_1-\mathbf{R}_4m_1,\mathbf{R}_2-\mathbf{R}_4m_2|i\Gamma|\mathbf{R}_3-\mathbf{R}_4m_3,\mathbf{0}m_4}$.

Therefore, once the Wannierization of $\Gamma$ using Eq.~\eqref{eq:Gamma_Bloch_rep} is complete, Eq.~\eqref{eq:Gamma_wannier_rep} provides an efficient and accurate approach to compute the quasiparticle interaction matrix elements in Bloch space, enabling an ultrafine sampling of electron momentum in the Brillouin zone.
Detailed parameters for constructing MLWFs and the verification of our Wannier interpolation framework for electron-electron interaction matrix elements are further provided in supplemental material section~10.

\section{Symmetries of the electronic viscosity}
\label{app:electron_viscosity_sym}

A close inspection of the electrical viscosity in Eq.~\eqref{eq:electron_viscosity} shows that $\eta_{ijkl}$ does not exhibit the proper symmetry of a general viscosity tensor, that is, $\eta_{ijkl}=\eta_{jikl}=\eta_{ijlk}=\eta_{klij}$~\cite{Fruchart2023};
Eq.~\eqref{eq:electron_viscosity} is only symmetric under the exchange of the index pairs $ij$ and $kl$.
This issue arises because the quantity $k^iv_s^j$ is not symmetric under the exchange of $i$ and $j$.
In the spirit of the treatment to symmetrize strain rate fields, the drift velocity gradient can be decomposed into a symmetric component and an antisymmetric rotation.
The fully symmetric dynamic electrical viscosity tensor is thus obtained by using the symmetrized relaxon drift velocity tensor $W^{(ij)}_\alpha\equiv(W^{ij}_\alpha+W^{ji}_\alpha)/2$ in Eq.~\eqref{eq:electron_viscosity}, where the round parentheses represent the symmetrization.
Only the symmetric part of $k^i v_s^j$ contributes to the macroscopic momentum flux, while its antisymmetric portion is associated with the vorticity of electron fluids.
Like the fourth-rank elastic tensor, the obtained electrical viscosity has a maximum of 21 independent components for 3D triclinic systems of the lowest symmetry and 6 for 2D oblique systems.
For isotropic systems such as graphene, it reduces to two components, the longitudinal ($\eta_{xxxx}$) and shear ($\eta_{xyxy}$) viscosities~\cite{Fruchart2023}.

\section{First-principles transport methodology}
The Wannierization and the subsequent interpolation of el-el Coulomb interaction matrix elements are implemented in the \texttt{Phoebe} code~\cite{Cepellotti2022}, which implements the relaxon solution to the BTE.
An in-house customized version has been employed to calculate el-el scattering rates and electrical resistivity and viscosity, to be released as part of an upcoming major version of \texttt{Phoebe}.

\begin{figure}[th!]
\centering
\includegraphics[width=0.99\linewidth]{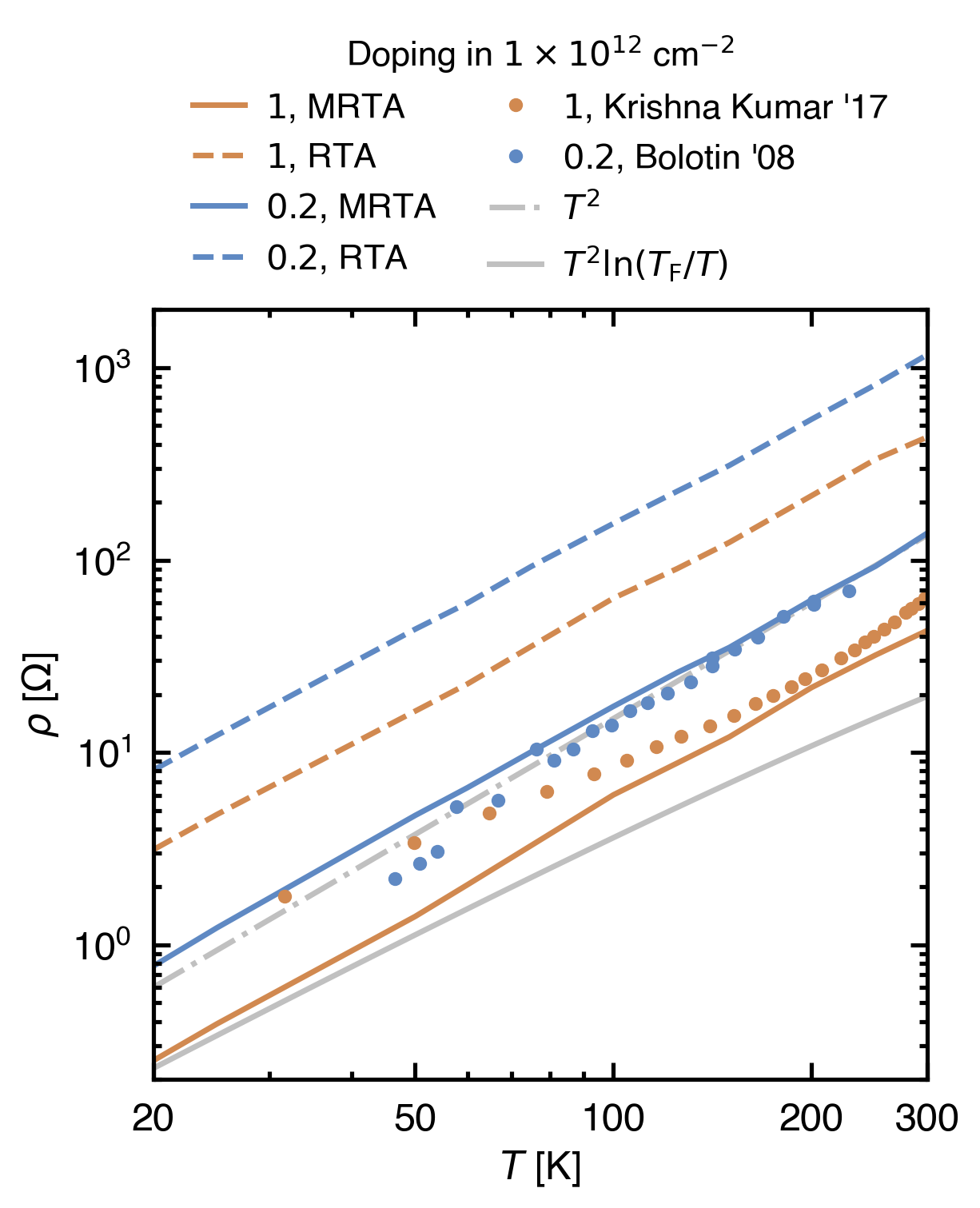}
\caption
{\textbf{Temperature-dependent electrical resistivities of doped monolayer graphene.}
The resistivities are obtained at the RTA (dashed lines) and MRTA (solid lines) levels, compared with experimental data from Krishna Kumar et al.~\cite{Kumar2017} and Bolotin et al.~\cite{Bolotin2008}.
The temperature-independent residual resistivity around zero temperature has been removed in experimental data.
The gray lines denote the respective temperature-scaling trends from conventional Fermi liquid theory, with the Fermi temperature $T_\mathrm{F}=1600$~K which corresponds to $n_\mathrm{e}=1\times10^{12}$ cm$^{-2}$ using our $GW$ Fermi velocity.
}
\label{fig:extended_rho}
\end{figure}

\begin{figure}[h!]
\centering
\includegraphics[width=0.99\linewidth]{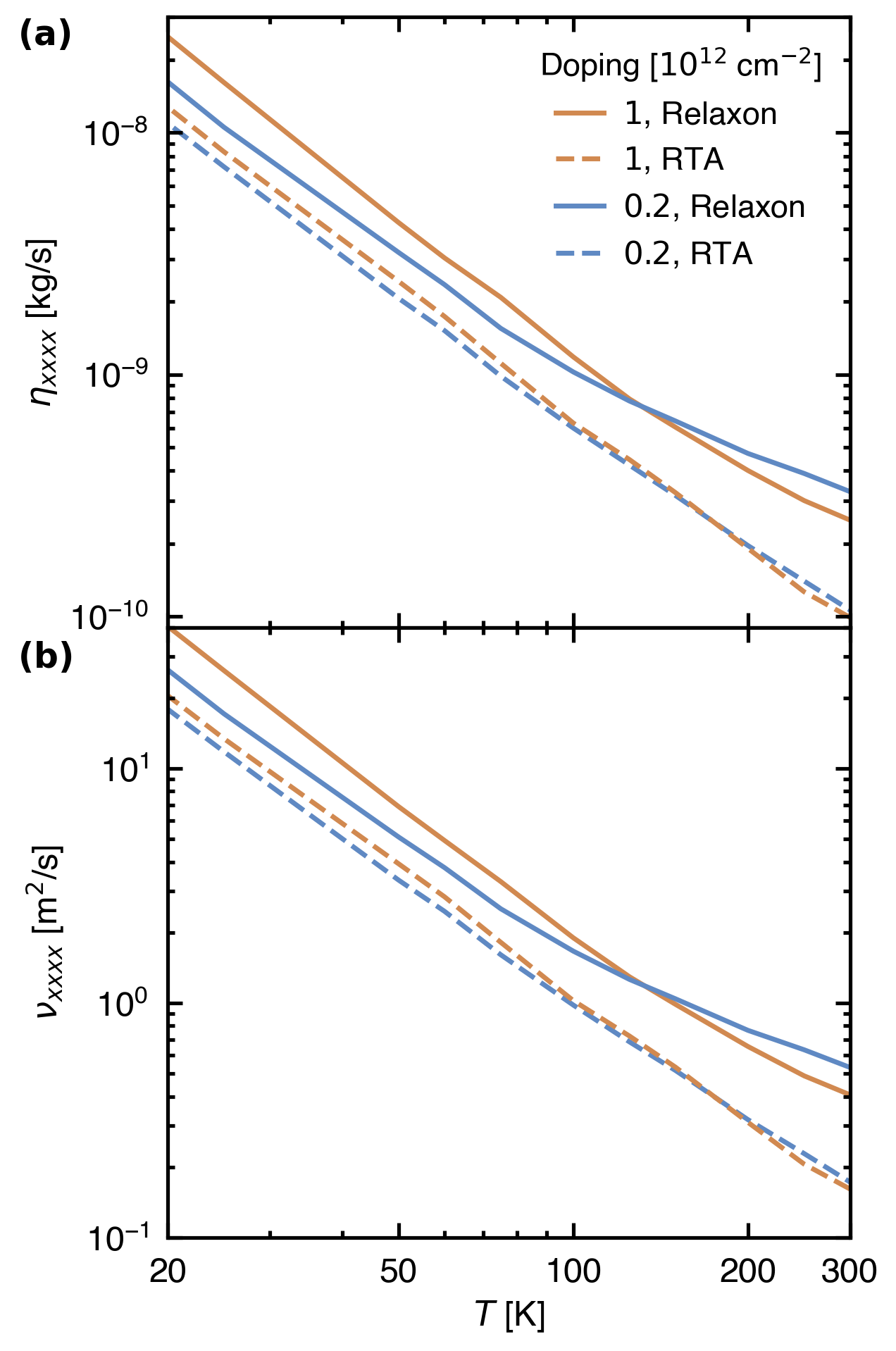}
\caption
{\textbf{Temperature-dependent longitudinal viscosity of doped graphene.}
(a) Dynamic ($\eta_{xxxx}$) and (b) kinematic ($\nu_{xxxx}$) longitudinal viscosities obtained at the RTA (dashed lines) and relaxon (solid lines) levels.
}
\label{fig:longitudinal_visc}
\end{figure}

The RTA-level relaxation time in Appendix~\ref{app:scattering_rates}
 Fig.~\ref{fig:band_ee_rates} are calculated on a $1000\times1000\times1$ $\mathbf{k}$-grid for all temperatures.
To provide a detailed view of particle states, the visualization of relaxon modes has adopted a higher resolution of the Brillouin zone, with a $\mathbf{k}$-grid of $1201\times1201\times1$ for the 300~K data in Fig.~\ref{fig:RT_relaxons} and $7001\times7001\times1$ for the 8~K data in Fig.~\ref{fig:low_temperature_relaxon}, respectively.
The transport properties shown in Fig.~\ref{fig:transport_coeffs} and Appendix Figs.~\ref{fig:extended_rho} and~\ref{fig:longitudinal_visc} are computed using a series of increasing $\mathbf{k}$-grids with decreasing temperatures, to accurately sample the increasingly narrow transport-relevant region around the Fermi level.
For a doping concentration of $n_\mathrm{e} = 1 \times 10^{12}$~cm$^{-2}$, $\mathbf{k}$-grids range from $6001\times6001\times1$ at 5~K to $701\times701\times1$ at 300~K.
For a doping concentration of $n_\mathrm{e} = 2 \times 10^{11}$~cm$^{-2}$, $\mathbf{k}$-grids range from $8501\times8501\times1$ at 5~K to $801\times801\times1$ at 300~K.
All calculations use a symmetric adaptive Gaussian smearing method for imposing energy conservation as introduced in Ref.~\cite{RayaMoreno2022}.
To provide additional stability against very small amounts of noise introduced in the interpolation procedures, we have numerically checked and reinforced the detailed balance conditions on the scattering matrix, as described in supplemental material section~6.

\section{Free carrier screening}
\label{app:carrier_screening}
The effect of free charge carriers has been shown to be significant for the electron lifetimes and related charge transport properties in doped monolayer graphene~\cite{Siegel2013}.
As our MBPT calculations are performed on semimetallic graphene with the vanishing Fermi surface, the obtained dielectric matrix and el-el interaction matrix elements are therefore doping-independent.
To mitigate the high computational cost of direct MBPT calculations at different carrier concentrations, we model the doping effect from free carrier screening by amending only the head term of the \textit{ab initio} dielectric matrix from \texttt{Yambo}.
The static screening in graphene as a function of doping concentration can be accurately described using an analytical expression derived from the Dirac cone model~\cite{Ando2006,Hwang2007b,Sohier2015}.
The model itself considers only the two linear $p_z$ bands and is defined by a single parameter, the Fermi velocity $v_\mathrm{F}$.
Using the random phase approximation and neglecting the local field effects (i.e., all $\mathbf{G\neq0}$ components), the static dielectric function reads $\epsilon\left(\mathbf{q}\right)=1-v_\mathrm{c}\left(\mathbf{q}\right)\chi^0\left(\mathbf{q}\right)$, where $v_\mathrm{c}\left(\mathbf{q}\right)\equiv\frac{2\pi e^2}{\left|\mathbf{q}\right|}$ is the 2D Coulomb kernel, and $\chi^0(\mathbf{q})$ is the irreducible polarizability.
With only the two $p_z$ orbitals in the Dirac cone model, at zero temperature and $\left|\mathbf{q}\right|\leq2k_\mathrm{F}$, $\chi^0\left(\mathbf{q}\right)$ and $\epsilon\left(\mathbf{q}\right)$ for doped graphene take the following forms~\cite{Ando2006,Hwang2007b,Sohier2015}:
\begingroup
\allowdisplaybreaks
\begin{align}
\chi^0\left(\mathbf{q}\right)&=-\dfrac{2k_\mathrm{F}}{\pi\hbar v_\mathrm{F}}, \label{eq:chi_dirac_low} \\
\epsilon(\mathbf{q})&=1+\dfrac{2e^2}{\hbar v_\mathrm{F}}\dfrac{2k_\mathrm{F}}{\left|\mathbf{q}\right|}. \label{eq:epsilon_dirac_low}
\end{align}
\endgroup
In the case of $\left|\mathbf{q}\right|\geq2k_\mathrm{F}$, they become:
\begingroup
\allowdisplaybreaks
\begin{align}
\chi^0\left(\mathbf{q}\right)&=-\dfrac{2k_\mathrm{F}}{\pi\hbar v_\mathrm{F}}\bigg[ \dfrac{\pi \left|\mathbf{q}\right|}{8k_\mathrm{F}}+1-\dfrac{1}{2}\sqrt{1-\dfrac{4k^2_\mathrm{F}}{\left|\mathbf{q}\right|^2}} \nonumber \\
&\quad\,-\dfrac{\left|\mathbf{q}\right|}{4k_\mathrm{F}}\sin^{-1}\left(\dfrac{2k_\mathrm{F}}{\left|\mathbf{q}\right|}\right)\bigg], \label{eq:chi_dirac_high} \\
\epsilon(\mathbf{q})&=1+\dfrac{2e^2}{\hbar v_\mathrm{F}}\dfrac{2k_\mathrm{F}}{\left|\mathbf{q}\right|}\bigg[\dfrac{\pi \left|\mathbf{q}\right|}{8k_\mathrm{F}}+1-\dfrac{1}{2}\sqrt{1-\dfrac{4k^2_\mathrm{F}}{\left|\mathbf{q}\right|^2}} \nonumber \\
&\quad\,-\dfrac{\left|\mathbf{q}\right|}{4k_\mathrm{F}}\sin^{-1}\left(\dfrac{2k_\mathrm{F}}{\left|\mathbf{q}\right|}\right)\bigg]. \label{eq:epsilon_dirac_high}
\end{align}
\endgroup
From the above Dirac cone model, the electronic screening in doped graphene depends on the relative magnitude of the momentum transfer $\mathbf{q}$ compared to the Fermi wave vector $k_\mathrm{F}=\sqrt{\pi n_\mathrm{e}}$.
In the limit of $k_\mathrm{F}\to0$, i.e., undoped graphene, it is easy to show $\chi^0\left(\mathbf{q}\right)=-\frac{\left|\mathbf{q}\right|}{4\hbar v_\mathrm{F}}$, and the dielectric function $\epsilon\left(\mathbf{q}\right)=1+\frac{\pi e^2}{2\hbar v_\mathrm{F}}$ becomes a constant independent of $\mathbf{q}$.

\clearpage
\onecolumngrid

\section{Conserved quantities and related hydrodynamic variables.}

\begin{table}[th!]
\centering
\label{tab:zero_modes}
\begin{ruledtabular}
\begin{tabular}{cccc}
Zero modes & Parity & Conserved quantities & Macroscopic observables \\
\hline
$\theta^T_{\mathbf{k}n}=\sqrt{\dfrac{\beta\bar{f}_{\mathbf{k}n}\left(1-\bar{f}_{\mathbf{k}n}\right)}{\EuScript{C}T}\varepsilon_{\mathbf{k}n}}$ & Even & Energy & Specific heat $\EuScript{C}$ \\
$\theta^\mu_{\mathbf{k}n}=\sqrt{\dfrac{\beta\bar{f}_{\mathbf{k}n}\left(1-\bar{f}_{\mathbf{k}n}\right)}{\EuScript{E}}}$
 & Even & Charge & Charge compressibility $\EuScript{E}$ \\
$\phi^i_{\mathbf{k}n}=\sqrt{\dfrac{\beta\bar{f}_{\mathbf{k}n}\left(1-\bar{f}_{\mathbf{k}n}\right)}{\EuScript{D}^{ii}}}\hbar k_i$
 & Odd & Momentum & Specific momentum $\EuScript{D}^{ij}$ \\
\end{tabular}
\end{ruledtabular}
\caption{\textbf{Zero relaxon modes and related hydrodynamic variables.}
There exist three special eigenvectors of the electron-electron collision operator, $\theta^T_{\mathbf{k}n}$, $\theta^\mu_{\mathbf{k}n}$, and $\phi^i_{\mathbf{k}n}$, which correspond to the conservation of energy, charge number (or chemical potential), and momentum, respectively.
These eigenmodes, known as zero modes, have zero eigenvalues (or infinite lifetimes) and well-defined parity.
The relevant macroscopic observables entering their definitions are specific heat $\EuScript{C}=\frac{\beta}{N_\mathbf{k}T}\sum_{\mathbf{k}n}\bar{f}_{\mathbf{k}n}(1-\bar{f}_{\mathbf{k}n})\varepsilon^2_{\mathbf{k}n}$, charge compressibility $\EuScript{E}=\frac{\beta}{N_\mathbf{k}}\sum_{\mathbf{k}n}\bar{f}_{\mathbf{k}n}(1-\bar{f}_{\mathbf{k}n})$, and specific momentum $\EuScript{D}^{ij}=\frac{\beta\hbar^2}{N_\mathbf{k}}\sum_{\mathbf{k}n}\bar{f}_{\mathbf{k}n}(1-\bar{f}_{\mathbf{k}n})k_i k_j$, where $\beta=\frac{1}{k_\mathrm{B}T}$ is the Boltzmann factor, $N_\mathbf{k}$ is the number of $\mathbf{k}$-points sampled in reciprocal space, $\hbar$ is the reduced Planck constant, and $\varepsilon_{\mathbf{k}n}$ is the quasiparticle energy in relation to the chemical potential $\mu$.
}
\end{table}

\section{Temperature scaling of the electron viscosity}

\begin{table}[th!]
\centering
\label{tab:fit_visco}
\begin{ruledtabular}
\begin{tabular}{ccccc}
$n_\mathrm{e}$ [cm$^{-2}$] & Methods & Low-$T$ & High-$T$ & Full-$T$ \\
\hline
\multirow{2}{*}{$0.2\times10^{12}$} & RTA & 1.833 (1.839) & 1.391 (1.588) & 1.724 (1.772) \\
& Relaxons & 1.863 (1.869) & 0.876 (1.074) & 1.591 (1.639) \\
\multirow{2}{*}{$1.0\times10^{12}$} & RTA & 1.848 (1.850) & 1.683 (1.732) & 1.822 (1.834) \\
& Relaxons & 1.964 (1.966) & 1.425 (1.473) & 1.845 (1.856) \\
\end{tabular}
\end{ruledtabular}
\caption{\textbf{Temperature dependence of the dynamic and kinematic shear viscosities.}
A power-law fit is performed to determine the $T^{-\lambda}$ dependence at the two typical electron-doped concentrations $n_\mathrm{e}$, with the exponential factors $\lambda$ extracted in this table.
We divide the full temperature range (5--300~K) into two regions: low-$T$ (5--75~K) and high-$T$ (100--300~K).
Both results at the RTA and relaxon levels are reported, where the exponential factors for dynamic and kinematic viscosities are presented without and with parentheses, respectively.
}
\end{table}

\clearpage
\twocolumngrid

\section{Electronic Structure}
\label{app:bands}
\begin{figure}[th!]
\centering
\includegraphics[width=0.9\linewidth]{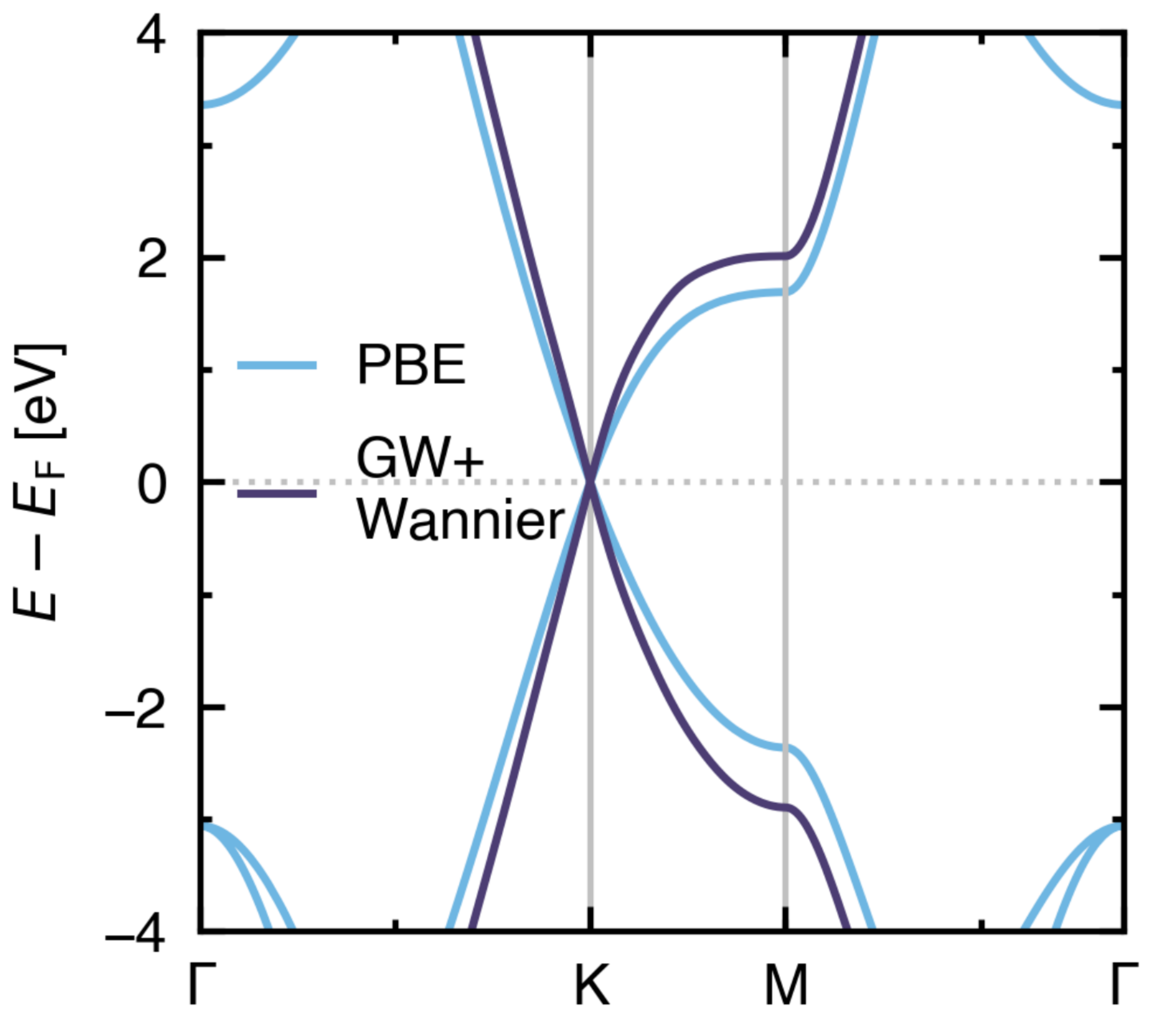}
\caption{\textbf{Band structures of graphene monolayer calculated at the PBE and $\boldsymbol{GW}$ levels}.
The $GW$ quasiparticle band structure (dark blue lines) used in this work, calculated originally on a $20\times20\times1$ $\mathbf{k}$-mesh and Wannier interpolated onto a dense path. The PBE band structure is included (light blue lines) as a point of comparison. 
}
\label{fig:ED_bands}
\end{figure}

\section{RTA Scattering Rates}
\label{app:scattering_rates}

\begin{figure}[th!]
\centering
\includegraphics[width=0.99\linewidth]{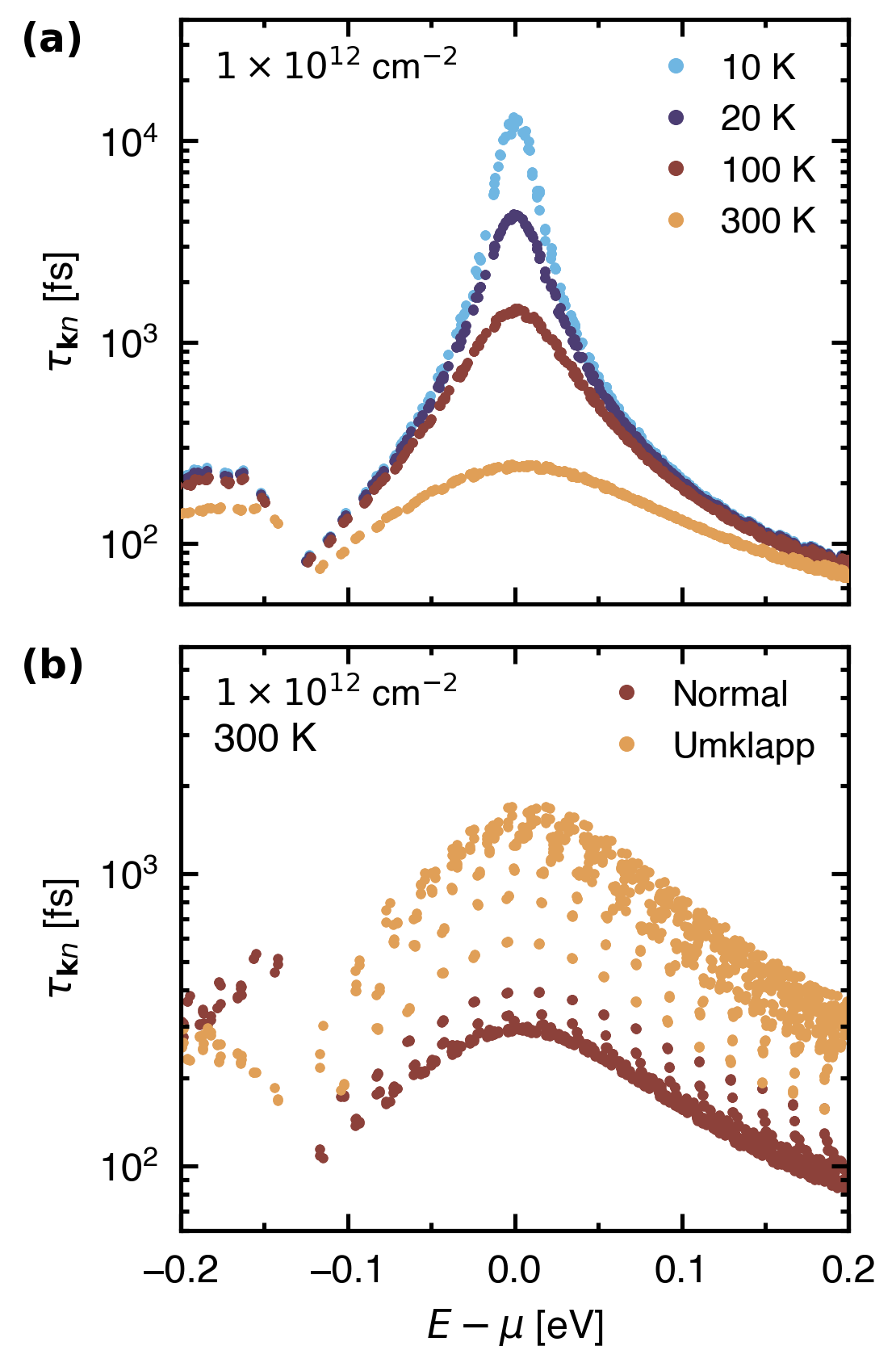}
\caption[Electron relaxation times in doped monolayer graphene]{\textbf{Electron relaxation times in doped monolayer graphene.}
The predicted el-el relaxation times, $\tau_{\mathbf{k}n}$, as a function of carrier energy for an electron doping of $n_\mathrm{e} = 1\times10^{12}$ cm$^{-2}$ and temperatures of (a) 10 (light blue), 20 (dark blue), 100 (red), and 300~K (yellow) as well as (b) the 300~K relaxation times partitioned into normal ($\tau^\mathcal{N}_{\mathbf{k}n}$ , red) and Umklapp ($\tau^\mathcal{U}_{\mathbf{k}n}$, yellow) processes. $\mathcal{N}$ processes dominate even at room temperature.
Though an exact classification of normal and Umklapp collisions is not well defined~\cite{Maznev2014}, 
These results qualitatively align with evidence of a hydrodynamic regime in graphene extending up to 200--300~K~\cite{Bandurin2016,Bandurin2018,Berdyugin2019,Kumar2017,Zeng2024,Kim2020,Sulpizio2019,Kumar2022,Huang2023,Palm2024}.
}
\label{fig:band_ee_rates}
\end{figure}

%
We demonstrate our method for el-el collisions in Eq.~\eqref{eq:scatt_mat_Omega_elements} by computing their relaxation times within the RTA for $n_\mathrm{e} = 1\times10^{12}$ cm$^{-2}$, a typical value for electron-doped graphene in hydrodynamic experiments~\cite{Bandurin2016,Bandurin2018,Berdyugin2019,Kumar2017,Zeng2024,Kim2020}. 
In Fig.~\ref{fig:band_ee_rates}(a), we show the evolution of these relaxation times $\tau_{\mathbf{k}n}$ as a function of increasing temperatures (10, 20, 100, and 300~K), which have the peak around $\mu$ and a minimum around the Dirac point energy at -0.15 eV.
The el-el scattering rates, the inverse of $\tau_{\mathbf{k}n}$, demonstrate a quadratic energy dependence, consistent with expectations from Fermi liquid theory.
As the temperature increases from 10 to 300~K, electron lifetimes decrease significantly, with $\tau_{\mathbf{k}n}$ for states near $\mu$ decreasing from $\sim$13000 fs at 10~K to $\sim$250 fs at 300~K, due to the broadening of the Fermi surface with temperature and an increase in the phase space for scattering.

\clearpage

\section{Electronic resistivity predictions}
\label{app:rho}

\vspace{15 em}

\section{Extended analysis of electronic viscosity}
\label{app:visc}

\begin{figure}[bh!]
\centering
\includegraphics[width=0.99\linewidth]{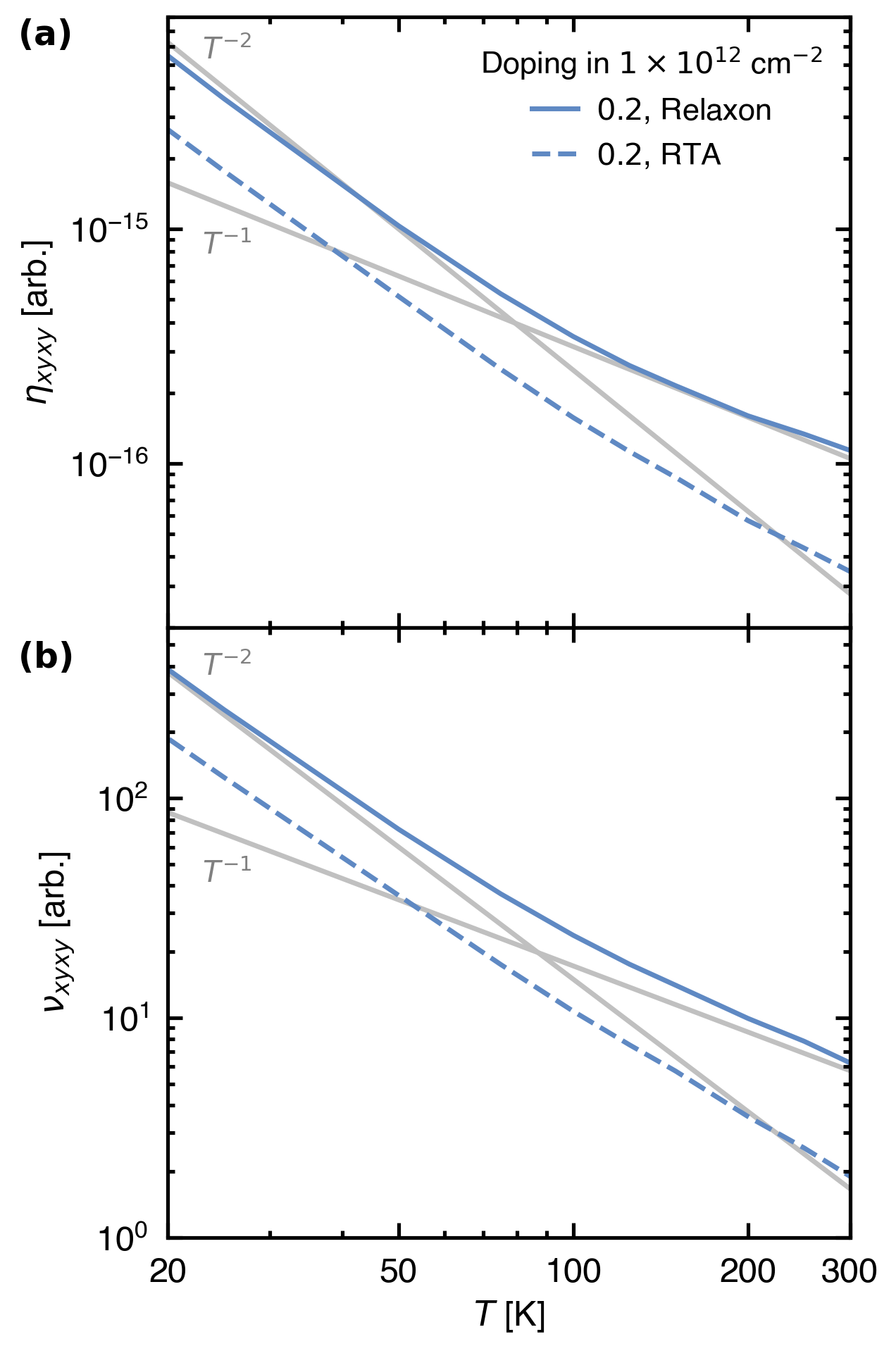}
\caption{\textbf{Phase-space effect on the temperature-dependent shear viscosity}
(a) Dynamic ($\eta_{xyxy}$) and (b) kinematic ($\nu_{xyxy}$) shear viscosities from the RTA (dashed lines) and relaxon (solid lines) solutions for an $n_e = 2 \times 10^{11}$ cm$^{-2}$ electron doping, with the interaction matrix elements $\Gamma = 1$ to isolate the influence of the phase space for el-el scattering.
}
\label{fig:gamma_1_viscosity}
\end{figure}

\begin{figure}[bh!]
\centering
\includegraphics[width=0.99\linewidth]{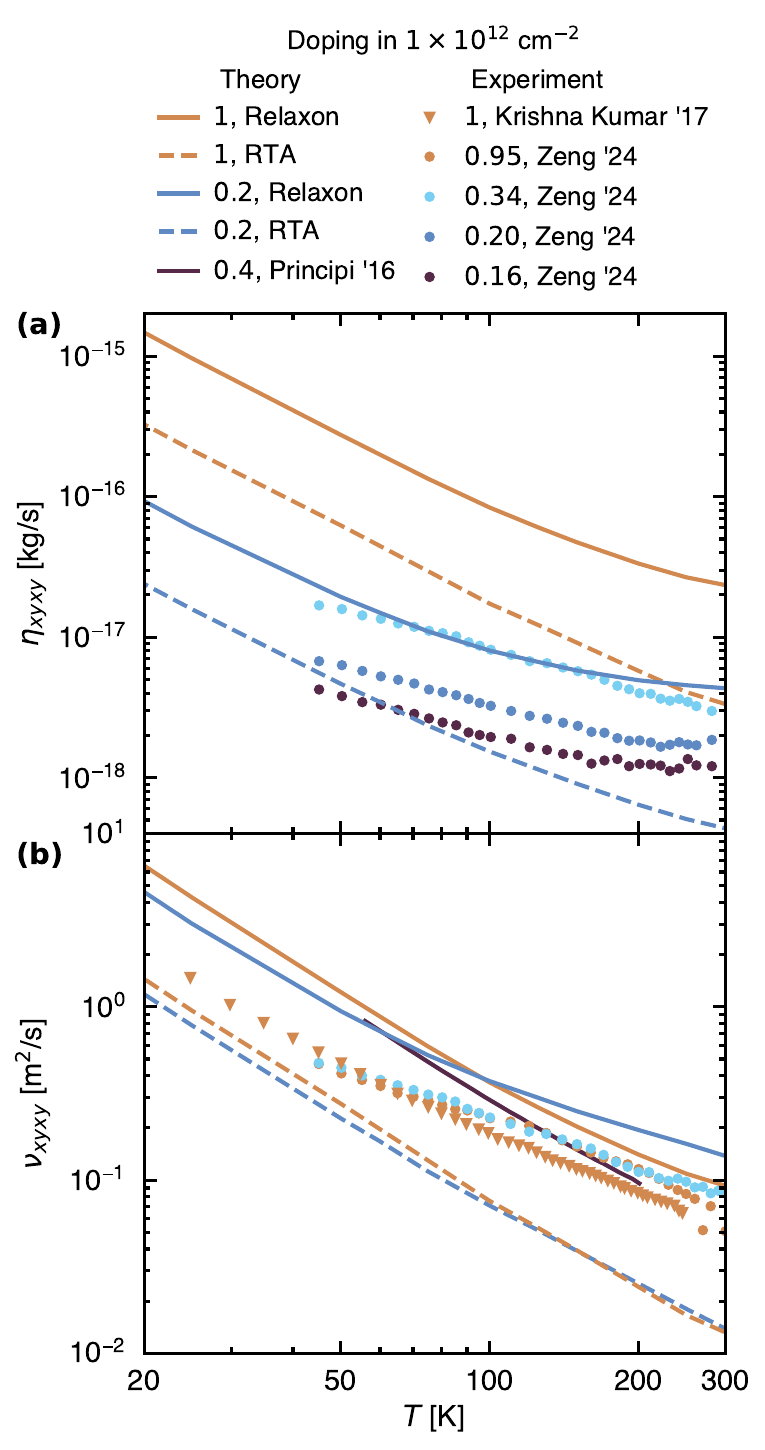}
\caption{\textbf{Temperature-dependent shear viscosity of doped monolayer graphene calculated at the PBE level.}
(a) Dynamic ($\eta_{xyxy}$) and (b) kinematic ($\nu_{xyxy}$) shear viscosities from the RTA (dashed lines) and relaxon (solid lines) solutions, compared with experimental data from Krishna Kumar et al.~\cite{Kumar2017} and Zeng et al.~\cite{Zeng2024} as well as previous theoretical calculations by Principi et al.~\cite{Principi2016}.
The calculations here are the same as those shown in Fig.~\ref{fig:transport_coeffs} of the main text, performed instead using the electronic structure at the PBE level.
}
\label{fig:PBE_visc}
\end{figure}

\clearpage
\bibliography{Bibliography}

\end{document}